\documentclass[preprint,review,12pt]{elsarticle}
\usepackage[margin=1in]{geometry}
\usepackage{amssymb}
\usepackage{amsmath}
\usepackage[mathscr]{euscript}
\usepackage{graphicx}
\usepackage{subcaption}
\usepackage{booktabs}
\usepackage[skip=10pt plus 2pt, indent=0pt]{parskip}
\usepackage{url}

\journal{International Journal of Solids and Structures}

\begin{document}

\begin{frontmatter}
    \title{An Exponentially Stiffening Micromorphic Material Model \\ for Fibrous Materials}
    
    \affiliation[RPI]{organization={MANE Department, Rensselaer Polytechnic Institute},
                addressline={2049 Jonsson Engineering Center, 110 8th Street}, 
                city={Troy},
                postcode={12180}, 
                state={New York},
                country={United States of America}}

    \author[RPI]{Zachary Knowlan}
    \ead{knowlz@rpi.edu}
    
    \author[RPI]{Jacob Merson\corref{CA}}
    \ead{mersoj2@rpi.edu}
    \cortext[CA]{Corresponding author at Rensselaer Polytechnic Institute.}

    \begin{abstract}
        Fibrous materials exhibit nonlocal, nonaffine, and nonlinear material behavior, the combination of which many continuum-scale models cannot describe.
        This work develops a finite strain exponentially-stiffening micromorphic model capable of capturing these material behaviors.
        We use a new relative strain measure, which enables physical interpretability of the micro displacement gradient field and the micromorphic material parameters.
        We explain the micromorphic material parameters in the context of nonaffinity, nonlocality, and effective stiffness of the model.
        The mathematics, finite-element implementation, and verification of this model are detailed.        
        Three simulations are used to demonstrate different capabilities of the model.
        We simulate biaxial extension to show how the model captures the well-established exponential strain stiffening of fibrous materials.
        We then simulate a contracting inclusion which illustrates how the length-scale dependent nonlocal behavior of the model can reproduce displacement fields from discrete fiber simulations.
        The extension of the finite strain exponentially-stiffening micromorphic model into 3-D is demonstrated on a cylinder loaded in both bending and torsion.
    \end{abstract}
    
\end{frontmatter}

\section{Introduction} \label{sec:Introduction}
    \noindent
Fibrous materials are an important class of materials that are common in biological and engineering applications.
These materials are inherently difficult to model due to their nonlocality, nonaffinity, and nonlinearity which are controlled by the properties of individual fibers, the type of cross-links, and the structure of the fiber networks \cite{parvez2023stiffening}.
In these materials, forces and moments are transmitted between cross-links over the length of the fiber, resulting in nonlocal interactions and an intrinsic network length scale.
These nonlocal interactions cause displacements to propagate over a longer distance than predicted by classical elasticity \cite{isaksson_structural_2009, GrimmerDisplacementPropagationFibrous2018}.
The deformation of these fiber networks can be described by multiple regimes, where the strain energy in each regime is dominated by a particular deformation mode \cite{picu_constitutive_2021, picu2022network}.
In the first regime, fibers bend and reorient themselves nonaffinely, often resulting in stresses less than those predicted by affine models \cite{HolzapfelNewConstitutiveFramework2000, BilliarBiaxialMechanicalProperties2000}.
In the second regime, fibers align and stretch axially, resulting in exponential strain stiffening \cite{Picu2018Possions, Kang2009NetStiff}.
The model developed in this work focuses on the first and second regimes of material behavior.

Several experimental studies have illustrated that nonaffinity and nonlocality contribute to the mechanical response of fibrous materials within the two aforementioned regimes of material behavior. 
Chandran and Barocas showed that an affine model over-predicts the stress field compared to a nonaffine network model \cite{chandran2006affine}.
Han et. al. developed a novel microscopy technique enabling the empirical observation of long-range effects due to stress stiffening \cite{han_cell_2018}.
Billiar and Sacks developed a method to obtain fiber orientations and used it to illustrate nonaffine fiber reorientations under biaxial testing \cite{billiar_method_1997}.
Rudnicki et. al. demonstrated that cells can mechanosense further than explained by continuum-level strain-stiffening finite element simulations \cite{rudnicki_nonlinear_2013}.
Burkel and Notbohm used contracting microspheres to illustrate fiber-scale nonaffine displacement fields \cite{burkel_heterogeneity_2018} and nonlocal force chains \cite{notbohm_microbuckling_2015, burkel_mechanical_2017} of heterogeneous fiber networks.

It follows that any accurate continuum-scale fibrous material model must represent both nonaffine and nonlocal material behavior.
For this reason, discrete fiber simulations are often used to model these materials \cite{parvez2023stiffening, GrimmerDisplacementPropagationFibrous2018, kakaletsis2023mechanics, dey2024evaluation, amjad2025strength}, but such methods are not scalable to engineering problems of interest.
Instead, affine material models are often used to solve larger problems, but require that the intrinsic length scale of the fiber network be infinitesimal relative to the size of the problem \cite{HolzapfelNewConstitutiveFramework2000, BilliarBiaxialMechanicalProperties2000, tong1976stress}.
An alternative approach is to use multiscale finite element modeling, which uses a representative volume element (RVE) to extract the material properties of the microstructure \cite{mersonNewOpensourceFramework2024, hadi2012multiscale, bhattacharya2017multiscale}.
However, affine and first-order-homogenized multiscale models are inappropriate for problems where the length scales of the geometry and the fiber network are not separated by orders of magnitude.
 
One promising solution to the existing gap in continuum-scale models for fibrous materials is a micromorphic continuum \cite{picu_constitutive_2021}.
A micromorphic continuum offers a computationally feasible method to capture both nonaffinity and nonlocality in a homogenized sense by enriching the kinematic description of a Cauchy continuum with additional degrees of freedom.
Two versions of the micromorphic model were introduced by Mindlin and Eringen respectively \cite{mindlinMicrostrucutureInLinearElasticity1964, EringenNonlinearMicroElastic1964, suhubi1964nonlinear} which consider that differential volumes can not only move in space but also rotate, stretch, and shear.
The micromorphic model also includes higher order terms in the balance equations that capture nonlocal behavior and add an intrinsic length scale.

The micromorphic model is the most comprehensive of generalized continua and considers the full gradient of the micro-deformation field and nine additional kinematic degrees of freedom.
The linear micromorphic model has been applied to heterogeneous materials such as foams \cite{dillard2006micromorphic, neff2007geometrically}.
However, extensions to finite-strain micromorphic kinematics such as 
\cite{isbuga2011three, sadeghi_large_def_micromorphic_2025, forest_finite-deformation_2020}
are somewhat uncommon in the literature.
Various simplifications have been made to the micromorphic model including micropolar and microstretch \cite{eringenMicrocontinuumFieldTheories1999}, as well as the relaxed micromorphic model \cite{neff_unifying_2014} which considers the curl of the micro-distortion tensor as opposed to the full gradient.
The relaxed micromorphic model has been used to study waves in metamaterials \cite{madeo2015wave, d2020effective}.

The complete micromorphic model is well-suited to describe fibrous materials because fibers bend, stretch, and rotate as the network deforms.
Previous work has established the connection between the micromorphic model and fibrous materials.
Mazouni et. al. used computational homogenization techniques to extract the micromorphic material parameters from discrete random fiber networks \cite{mazouni_micormorphic_homogenization_2026}.
Skatulla et. al. developed a novel constitutive model that uses the additional degrees of freedom of the micromorphic model to describe nonaffine fiber reorientations during deformation \cite{SkatullaLocalMicromorphic2021}.

The model developed in this work builds upon the finite-deformation isotropic micromorphic formulation developed by Isbuga and Regueiro \cite{isbuga2011three} and the Fung-type exponentially stiffening material model used by Sun and Sacks \cite{sun2005finite}.
The proposed material description can capture both nonlocal length-scale effects and nonaffine deformations 
while preserving the well-established exponential stiffening of the network without resorting to fiber-resolved models.
The contributions of this work are:
\begin{itemize}
    \item A novel finite-deformation micromorphic formulation that extends anisotropic Fung elasticity to represent exponential strain stiffening and intrinsic length-scale effects in fibrous materials.
    \vspace{-0.5em}
    \item A finite-deformation relative strain measure that quantifies nonaffinity between the macroscopic and microscopic deformation fields and clarifies the physical interpretation of the micromorphic material parameters.
    \vspace{-0.5em}
    \item A mixed finite-element implementation verified using the method of manufactured solutions and shown to reproduce the experimentally calibrated biaxial response \cite{sun2005finite}.
    \vspace{-0.5em}
    \item A quantitative investigation of the interaction between intrinsic length scale and exponential strain stiffening through three numerical examples, including their effects on displacement propagation under nonuniform loading.
    \vspace{-0.5em}
    \item An open-source implementation of finite strain micromorphic elasticity released under the BSD 3-Clause License available at \url{https://github.com/LACES-LAB/micromorphic}.
\end{itemize}

Indicial notation is used throughout this work where summation is applied on repeated indices (e.g. $\varepsilon_{kk} = \varepsilon_{11} + \varepsilon_{22} + \varepsilon_{33}$) and derivatives are denoted by a comma (e.g. $u_{1,1} = \partial u_{1} / \partial X_{1}$ and $u_{i,j} = \nabla \mathbf{u}$).
We assume a Cartesian reference frame for both the formulation and problems considered in this work.
Uppercase letters such as $V$ and $A$ (volume and area, respectively) refer to the reference configuration while lowercase letters $v$ and $a$ refer to the current configuration.

The remainder of this article is organized as follows: 
section \ref{sec:MaterialModel} describes the micromorphic kinematics, postulated form of the Helmholtz free energy function, strain measures, and derived conjugate stress measures,
section \ref{sec:Implementation} outlines the finite element spaces, weak residual, and linearization,
section \ref{sec:NumericalExamples} shows three example problems to illustrate the behavior of the model,
and section \ref{sec:Conclusion} discusses important conclusions and future work.

\section{Micromorphic Continuum Description} \label{sec:MaterialModel}
\begin{figure}[htbp]
    \centering
    \includegraphics[width=0.4\linewidth]{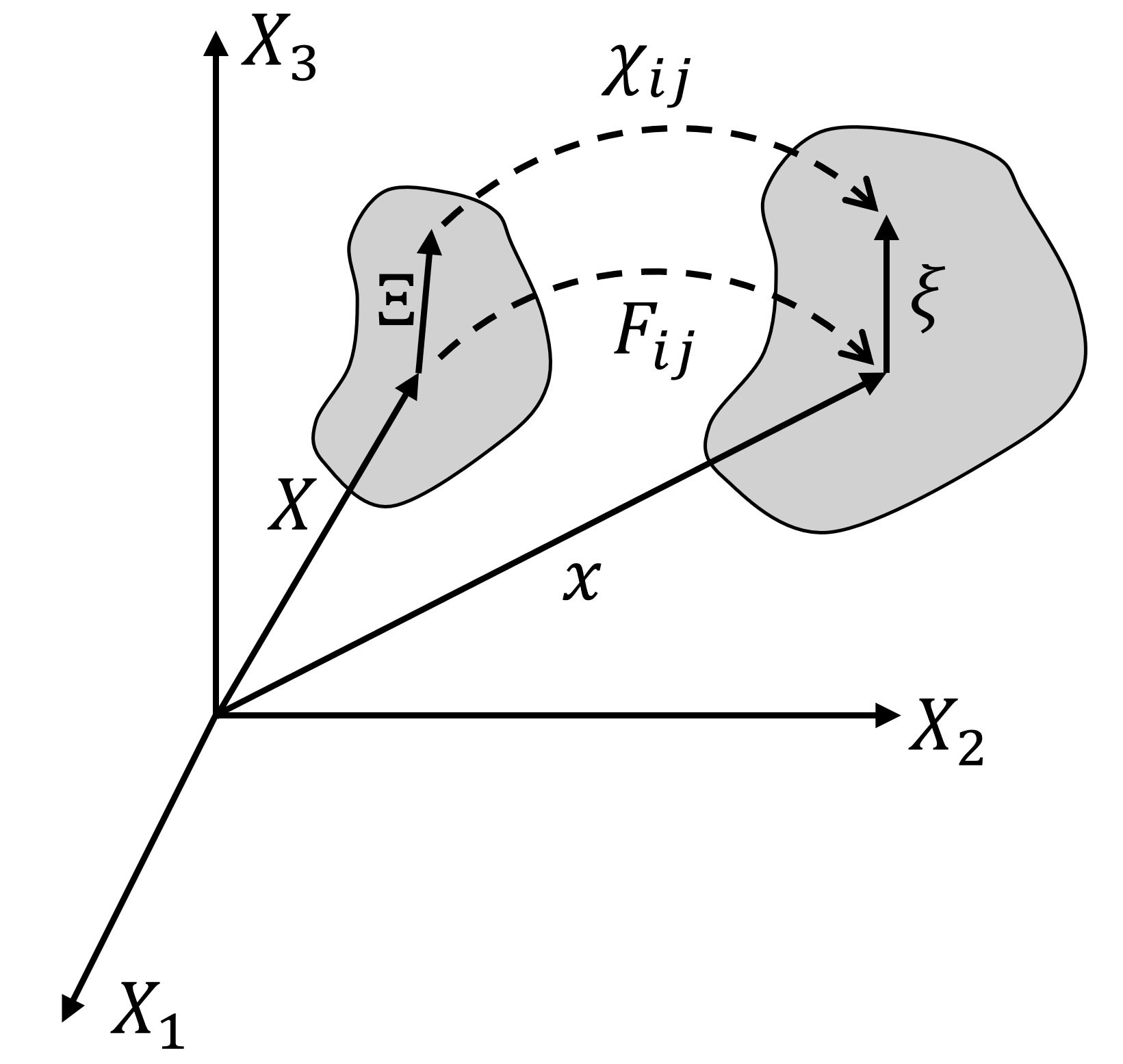}
    \caption{Kinematics of the micromorphic model.}
    \label{fig:MicromorphicKinematics}
\end{figure}

    \noindent
The micromorphic material model enriches classical elasticity by considering that differential volumes can rotate, shear, and stretch.
This results in twelve total kinematic degrees of freedom described by the displacement vector $u_i$ and the micro displacement gradient $\phi_{ij}$.
Figure \ref{fig:MicromorphicKinematics} shows the kinematic mapping first introduced by Eringen and Suhubi \cite{EringenNonlinearMicroElastic1964, suhubi1964nonlinear} and subsequently used in Isbuga and Regueiro's formulation \cite{isbuga2011three}.
Here the deformation gradient $F_{ij}$ maps a differential line element from reference position $X$ to deformed position $x$ and the micro deformation gradient $\chi_{ij}$ maps the undeformed director $\Xi$ to deformed director $\xi$.
The Green-Lagrange, relative, and double strain measures are constructed using products of these deformation measures and their gradients given by
\begin{equation} \label{eq:Strains}
    E_{ij} = \frac{1}{2} \left ( F_{ki} F_{kj} - \delta_{ij} \right ),
    \quad 
    \mathscr{E}_{ij} = F_{ki} ( F_{kj} - \chi_{kj}),
    \quad \text{and} \quad 
     \Gamma_{ijk} = F_{mi} \chi_{mj,k} 
\end{equation}
The novelty of this model comes from the relative strain measure used in equation \eqref{eq:Strains} and the postulated form of the Helmholtz free energy function in equation \eqref{eq:Helmholtz}.
The relative strain measure in equation \eqref{eq:Strains} has the advantage that in the limit of affine material representation (i.e. $F_{ij} = \chi_{ij}$), it is zero.
The Helmholtz free energy function is postulated to be 
\begin{equation} \label{eq:Helmholtz}
    \rho_0 \psi
    = \frac{a}{2} \big ( \exp \big ( E_{kl} A_{klmn} E_{mn} \big ) - 1 \big ) 
    + \frac{1}{2} \mathscr{E}_{kl} B_{klmn} \mathscr{E}_{mn}
    + \frac{1}{2} \Gamma_{klm} C_{klmnpq} \Gamma_{npq}
    + E_{kl} D_{klmn} \mathscr{E}_{mn},
\end{equation}
which combines the Fung-exponential free energy from Sun and Sacks \cite{sun2005finite} with the quadratic micromorphic free energy terms from Isbuga and Regueiro \cite{isbuga2011three}.
The combination of energetic terms in equation \eqref{eq:Helmholtz} captures the nonaffine and exponentially strain-stiffening behavior in regimes I and II respectively \cite{picu2022network}.
At small strains in regime I, the second, third, and fourth terms of equation \eqref{eq:Helmholtz} describe the nonaffine deformations and nonlocal fiber behavior, while the first term preserves the well-established exponential strain-stiffening of regime II.
The Fung-exponential in equation \eqref{eq:Helmholtz} for three-dimensional anisotropic strains is given by
\begin{equation} \label{eq:FungTensor}
\begin{aligned}
    \Lambda
    = E_{kl} A_{klmn} E_{mn} 
    = & A_1 E_{11}^2 
    + A_2 E_{22}^2 
    + 2 A_3 E_{11} E_{22} 
    + A_4 E_{12}^2 
    + 2 A_5 E_{12} E_{11} 
    + 2 A_6 E_{12} E_{22} \\ &
    + 2 A_7 E_{12} E_{33}
    + 2 A_8 E_{12} E_{23}
    + 2 A_9 E_{12} E_{13}
    + A_{10} E_{33}^2
    + 2 A_{11} E_{11} E_{33} \\ & 
    + 2 A_{12} E_{22} E_{33}
    + A_{13} E_{13}^2
    + 2 A_{14} E_{13} E_{11}
    + 2 A_{15} E_{13} E_{22}
    + 2 A_{16} E_{13} E_{33} \\ & 
    + 2 A_{17} E_{13} E_{23}
    + A_{18} E_{23}^2
    + 2 A_{19} E_{23} E_{11}
    + 2 A_{20} E_{23} E_{22}
    + 2 A_{21} E_{23} E_{33}.
\end{aligned}
\end{equation}
The choice of an anisotropic Fung-exponential is motivated by Sun and Sacks \cite{sun2005finite} who demonstrated the efficacy of the 2-D equivalent functional form in equation \eqref{eq:ReducedFungTensor} at modeling planar tissues with in-plane shear.
\begin{equation} \label{eq:ReducedFungTensor}
    \Lambda
    = E_{kl} A_{klmn} E_{mn} 
    = A_1 E_{11}^2 
    + A_2 E_{22}^2 
    + 2 A_3 E_{11} E_{22} 
    + A_4 E_{12}^2 
    + 2 A_5 E_{12} E_{11} 
    + 2 A_6 E_{12} E_{22}
\end{equation}
The three isotropic micromorphic material tensors in equation \eqref{eq:Helmholtz} are given by
\begin{equation}
    B_{klmn} 
    = \eta  \delta_{kl} \delta_{mn} 
    + \kappa \delta_{km} \delta_{ln} 
    + \nu \delta_{kn} \delta_{lm},
\end{equation}
\begin{equation}
\begin{aligned}
    C_{klmnpq} 
    = & \tau_1 \big ( \delta_{kl} \delta_{mn} \delta_{pq} + \delta_{kq} \delta_{lm} \delta_{np} \big ) 
    + \tau_2 \big ( \delta_{kl} \delta_{mp} \delta_{nq} + \delta_{km} \delta_{lq} \delta_{np} \big ) 
    + \tau_3 \delta_{kl} \delta_{mq} \delta_{np} \\ & 
    + \tau_4 \delta_{kn} \delta_{lm} \delta_{pq} 
    + \tau_5 \big ( \delta_{km} \delta_{ln} \delta_{pq} + \delta_{kp} \delta_{lm} \delta_{nq} \big )
    + \tau_6 \delta_{km} \delta_{lp} \delta_{nq}
    + \tau_7 \delta_{kn} \delta_{lp} \delta_{mq} \\ & 
    + \tau_8 \big ( \delta_{kp} \delta_{lq} \delta_{mn} + \delta_{kq} \delta_{ln} \delta_{mp} \big )
    + \tau_9 \delta_{kn} \delta_{lq} \delta_{mp}
    + \tau_{10} \delta_{kp} \delta_{ln} \delta_{mq}
    + \tau_{11} \delta_{kq} \delta_{lp} \delta_{mn},
\end{aligned}
\end{equation}
and 
\begin{equation}
    D_{klmn} 
    = \tau \delta_{kl} \delta_{mn} 
    + \sigma \big ( \delta_{km} \delta_{ln} + \delta_{kn} \delta_{lm} \big ).
\end{equation}
The choice of micromorphic isotropy is done to avoid 
the determination of the eight hundred eighty-two possible anisotropic micromorphic-specific material constants \cite{mindlinMicrostrucutureInLinearElasticity1964} while still representing nonaffine and nonlocal material behavior.
In two and three dimensions the proposed model has twenty-three and thirty-eight respective material constants.
The linearized forms of the PK2-type stress definitions from \cite{EringenNonlinearMicroElastic1964, isbuga2011three} in terms of the deformation tensors $\mathscr{C}_{kl} = F_{mk} F_{ml}$, $\Psi_{kl} = F_{mk} \chi_{ml}$, and $\Gamma_{ijk}$ are
\begin{equation} \label{eq:UnsymmetricStressDefinition}
    S_{kl} 
    = 2 \frac{ \partial ( \rho_0 \psi )}{\partial \mathscr{C}_{kl}} 
    + \frac{ \partial ( \rho_0 \psi )}{\partial \Psi_{kl}}
\end{equation}
\begin{equation} \label{eq:SymmetricStressDefinition}
     \Sigma_{kl}
     = 2 \frac{ \partial ( \rho_0 \psi )}{\partial \mathscr{C}_{kl}} 
     + 2 \text{sym} \left ( \frac{ \partial ( \rho_0 \psi )}{\partial \Psi_{kl}} \right )
\end{equation}
and
\begin{equation} \label{eq:DoubleStressDefinition}
    M_{klm} = \frac{ \partial ( \rho_0 \psi )}{\partial \Gamma_{lmk}}.
\end{equation}
Evaluating these derivatives yields the unsymmetric stress tensor
\begin{equation} \label{eq:UnsymmetricStress}
    S_{kl} = \frac{a}{2} \bigg ( \frac{\partial \Lambda}{ \partial E_{kl}} \bigg ) 
    \exp \big ( \Lambda \big )
    + \tau E_{pp} \delta_{kl}
    + 2 \sigma E_{kl}
    + (\eta + \tau)\mathscr{E}_{pp} \delta_{kl}
    + (\nu + \sigma) \mathscr{E}_{kl} 
    + (\kappa + \sigma) \mathscr{E}_{lk},
\end{equation}
symmetric stress tensor
\begin{equation} \label{eq:SymmetricStress}
    \Sigma_{kl} = \frac{a}{2} \bigg ( \frac{\partial \Lambda}{ \partial E_{kl}} \bigg ) 
    \exp \big ( \Lambda \big )
    + \tau \mathscr{E}_{pp} \delta_{kl} 
    + \sigma (\mathscr{E}_{kl} + \mathscr{E}_{lk}),
\end{equation}
and double stress tensor 
\begin{equation} \label{eq:DoubleStress}
\begin{aligned}
    M_{klm} = & 
    \tau_1 \big ( \Gamma_{kpp} \delta_{lm} + \Gamma_{ppl} \delta_{mk} \big ) 
    + \tau_2 \big ( \Gamma_{qkq} \delta_{lm} + \Gamma_{ppm} \delta_{lk} \big ) 
    + \tau_3 \Gamma_{ppk} \delta_{lm} \\ & 
    + \tau_4 \Gamma_{lpp} \delta_{km}
    + \tau_5 \big ( \Gamma_{mpp} \delta_{lk} + \Gamma_{qlq} \delta_{mk} \big )
    + \tau_6 \Gamma_{qmq} \delta_{lk}
    + \tau_7 \Gamma_{lmk} \\ & 
    + \tau_8 \big ( \Gamma_{klm} + \Gamma_{mkl} \big )
    + \tau_9 \Gamma_{lkm}
    + \tau_{10} \Gamma_{mlk}
    + \tau_{11} \Gamma_{kml}.
\end{aligned}
\end{equation}
The double stress (also referred to as hyperstress) in equation \eqref{eq:DoubleStress} arises from gradients of the micro displacement gradient $\phi_{ij}$.
These stress measures are pushed forward into the current configuration using the Piola-type transformations
\begin{equation} \label{eq:PiolaTransforms}
    \sigma_{ij} = \frac{1}{J} F_{ik} S_{km} F_{jm},
    \quad
    s_{ij} = \frac{1}{J} F_{ik} \Sigma_{km} F_{jm},
    \quad \text{and} \quad
    m_{kij} = \frac{1}{J} F_{km} F_{in} M_{mnp} \chi_{jp}
\end{equation}
respectively.
The balance laws are given by 
\begin{equation} \label{eq:BLM}
    \sigma_{ji,j} + \rho f_i = 0
\end{equation}
and
\begin{equation} \label{eq:BAM}
    m_{kij,k} + \sigma_{ji} - s_{ji} + \rho \Theta_{ij} = 0
\end{equation}
where $f_i$ and $\Theta_{ij}$ are the body forces and body couples respectively.
Note that in a micromorphic continuum, equations \eqref{eq:BLM} and \eqref{eq:BAM} must be solved as a system of coupled partial differential equations.
This differs from a Cauchy continuum where the balance of angular momentum yields the a priori result that the stress tensor must be symmetric, but does not have to be solved to obtain the displacement field.

\section{Methods} \label{sec:Implementation}
\subsection{Finite Element Spaces}
The following weak residual derivation largely follows Isbuga and Regueiro \cite{isbuga2011three} and is included here solely for completeness. We solve the above balance equations for the degrees of freedom $u_i$ and $\phi_{ij}$ using a mixed finite element space.
The infinite dimensional, kinematically admissible weighting and trial function spaces for the displacements $u_i$ are 
\begin{equation*}
    \mathcal{V} 
    = \big \{ w_i \big | w_i \in H^1, w_i |_{\Gamma_g} = 0 \big \}
    \quad \text{and} \quad 
    \delta
    = \big \{ u_i \big | u_i \in H^1, u_i |_{\Gamma_g} = g_{i} \big \}.
\end{equation*}
The infinite dimensional, kinematically admissible weighting and trial function spaces for the micro displacement gradients $\phi_{ij}$ are 
\begin{equation*}
    \mathcal{W}
    = \big \{ \omega_{ij} \big | \omega_{ij} \in H^1, \omega_{ij} |_{\Gamma_{\mathscr{G}}} = 0 \big \}
    \quad \text{and} \quad
    \zeta
    = \big \{ \phi_{ij} \big | \phi_{ij} \in H^1, \phi_{ij} |_{\Gamma_{\mathscr{G}}} = \mathscr{G}_{ij} \big \}.
\end{equation*}
The mixed weighting and trial function spaces must belong to both the respective displacement and micro displacement gradient spaces and are defined as
\begin{equation*}
    \mathscr{X} = \mathscr{V} \times \mathscr{W}
    \quad \text{and} \quad 
    \Upsilon = \delta \times \zeta
\end{equation*}

\subsubsection{Balance of Linear Momentum}
Multiplying equation \eqref{eq:BLM} by the weighting function $w_i$ and integrating over the current volume $v$ yields
\begin{equation*}
     \mathbf{R}_u
     = -\int_{v} w_i ( \sigma_{ji,j} + \rho f_i ) \: dv
     \quad \forall \: w_i \in \mathscr{V}.
\end{equation*}
Using the divergence theorem and integration by parts this residual can be rewritten as
\begin{equation*}
    \mathbf{R}_u
    = \int_{v} w_{i,j} \sigma_{ji} \: dv
    - \int_{v} w_i \rho f_i \: dv
    - \int_{a} w_i \sigma_{ji} n_j \: da
    \quad \forall \: w_i \in \mathscr{V}
\end{equation*}
where $a$ refers to an area in the current configuration.
Transforming the integral from the current to reference configuration yields
\begin{equation*}
    \mathbf{R}_u
    = \int_{V} W_{i,k} S_{km} F_{im} \: dV
    - \int_{A} W_i T_i \: dA
    - \int_V W_i \rho_0 f_i \: dV
    \quad \forall \: w_i \in \mathscr{V}
\end{equation*}
where $V$ and $A$ refer to volume and area in the reference configuration and $T_i = S_{km} F_{im} N_k$ are PK1-type force tractions.
Choosing to represent the weighting function $W_i$ as a sum of constants multiplied by the shape functions in the reference configuration the balance of linear momentum residual is 
\begin{equation} \label{eq:BLM_residual}
    \big ( \mathbf{R}_{u} \big ) _{i}^{B}
    = \int_{V} N^B_{,k} S_{km} F_{im} \: dV
    - \int_{A} N^B T_i \: dA
    - \int_V N^B \rho_0 f_i \: dV.
\end{equation}
where $B$ is the nodal shape function index in the displacement space.

\subsubsection{Balance of Angular Momentum}
Multiplying equation \eqref{eq:BAM} by the weighting function $\omega_{ij}$ and integrating over the current volume $v$ yields
\begin{equation*}
    \mathbf{R}_{\phi}
    = -\int_{v} \omega_{ij} \big ( m_{kij,k} + \sigma_{ji} - s_{ji} + \rho \Theta_{ij} \big ) \: dv 
    \quad \forall \: \omega_{ij} \in \mathscr{W}.
\end{equation*}
Using divergence theorem and integration by parts this residual can be rewritten as 
\begin{equation*}
    \mathbf{R}_{\phi}
    = \int_{v} \omega_{ij,k} m_{kij} 
    + \omega_{ij} ( s_{ji} - \sigma_{ji} ) \: dv
    - \int_{a} \omega_{ij} m_{kij} n_{k} \: da 
    - \int_{v} \omega_{ij} \rho \Theta_{ij} \: dv
    \quad \forall \: \omega_{ij} \in \mathscr{W}.
\end{equation*}
where $a$ refers to the current area.
Transforming the integral from the current to reference configuration yields
\begin{equation*}
    \mathbf{R}_{\phi}
    = \int_{V} \Omega_{ij,m} F_{in} M_{mnp} \chi_{jp}
    + \Omega_{ij}  F_{jq} ( \Sigma_{qm} - S_{qm} ) F_{im} \: dV 
    - \int_{A} \Omega_{ij} D_{ij} \: dA
    - \int_{V} \Omega_{ij} \rho_0 \Theta_{ij} \: dV
    \quad \forall \: \omega_{ij} \in \mathscr{W}.
\end{equation*}
where $V$ and $A$ refer to volume and area in the reference configuration and $D_{ij} = F_{in} M_{knp} \chi_{jp} N_{k} $ are PK1-type double tractions.
Choosing to represent the weighting function $\Omega_{ij}$ as a sum of constants multiplied by the shape functions the balance of angular momentum residual is 
\begin{equation} \label{eq:BAM_residual}
    \big ( \mathbf{R}_{\phi} \big )^{C}_{ij}
    = \int_{V} N^C_{,m} F_{in} M_{mnp} \chi_{jp}
    + N^C F_{jq} ( \Sigma_{qm} - S_{qm} ) F_{im} \: dV
    - \int_{A} N^C D_{ij} \: dA
    - \int_{V} N^C \rho_0 \Theta_{ij} \: dV.
\end{equation}
where $C$ is the nodal shape function index in the micro displacement gradient space.

\subsection{Linearization}
The mixed finite element formulation used in this work results in a block-structured linear system that must be solved for each Newton-Raphson update as shown in equation \eqref{eq:LinearSystem}.
\begin{equation} \label{eq:LinearSystem}
    \begin{bmatrix}
    \mathbf{R}_{u,u} & \mathbf{R}_{u, \phi} \\
    \mathbf{R}_{\phi, u} & \mathbf{R}_{\phi, \phi} \\
    \end{bmatrix}
    \begin{Bmatrix}
        \delta u \\
        \delta \phi \\
    \end{Bmatrix}
    = 
    \begin{Bmatrix}
        - \mathbf{R}_u \\
        - \mathbf{R}_{\phi} \\
    \end{Bmatrix}
\end{equation}
where $R_{u,u}$ and $R_{\phi,u}$ are the residuals linearized with respect to a nodal displacement $u_i^D$ and $R_{u, \phi}$ and $R_{\phi, \phi}$ are the residuals linearized with respect to a nodal micro displacement gradient $\phi^G_{ij}$.
Differentiating equation \eqref{eq:BLM_residual} with respect to a nodal displacement $u^D_v$ yields
\begin{equation}
    \mathbf{R}_{u,u} =
    \frac{\partial \big ( \mathbf{R}_u \big )^B_{i}}{\partial u^D_{v}} 
    = \int_V N^B_{,k} \bigg ( 
    \bigg ( \frac{\partial S_{km}}{ \partial E_{pq}} 
    \frac{\partial E_{pq}}{\partial u^D_{v}} 
    + \frac{\partial S_{km}}{ \partial \mathscr{E}_{pq}} 
    \frac{\partial \mathscr{E}_{pq}}{\partial u^D_{v}}
    \bigg ) F_{im} 
    + S_{km} \bigg ( \frac{\partial F_{im}} {\partial u^D_{v}} \bigg ) \bigg ) \: dV.
\end{equation}
Differentiating equation \eqref{eq:BLM_residual} with respect to a nodal micro displacement gradient $\phi^G_{vw}$ yields
\begin{equation}
    \mathbf{R}_{u,\phi} 
    = \frac{\partial \big ( \mathbf{R}_u \big )^B_{i}}{\partial \phi^G_{vw}} 
    = \int_V N^B_{,k}
    \bigg ( \frac{\partial S_{km}}{ \partial \mathscr{E}_{pq}} 
    \frac{\partial \mathscr{E}_{pq}}{\partial \phi^G_{vw}}
    \bigg ) F_{im} \: dV.
\end{equation}
Differentiating equation \eqref{eq:BAM_residual} with respect to a nodal displacement $u^D_v$ yields 
\begin{equation}
\begin{aligned}
    \mathbf{R}_{\phi,u}
    = \frac{\partial \big ( \mathbf{R}_{\phi} \big )^C_{ij}}{\partial u^D_v}  = &
    \int_V N^C_{,m} \bigg ( 
    \bigg ( \frac{\partial F_{in}}{\partial u^D_v} \bigg ) M_{mnp} \chi_{jp}
    + F_{in} \bigg ( \frac{\partial M_{mnp}}{\partial \Gamma_{qrs} } 
    \frac{\partial \Gamma_{qrs}}{{\partial u^D_v} }\bigg ) \chi_{jp} \bigg ) \\ & 
    + N^C \bigg ( \frac{\partial F_{jq}} {\partial u^D_v} \bigg ) \big ( \Sigma_{qm} - S_{qm} \big ) F_{im} 
    + N^C F_{jq} \big ( \Sigma_{qm} - S_{qm} \big ) \bigg ( \frac{\partial F_{im}} {\partial u^D_v} \bigg ) \\ &
    + N^C F_{jq} \bigg (
    \frac{\partial \Sigma_{qm}}{ \partial E_{kl}} 
    \frac{\partial E_{kl}}{\partial u^D_v} 
    + \frac{\partial \Sigma_{qm}}{ \partial \mathscr{E}_{kl}} 
    \frac{\partial \mathscr{E}_{kl}}{\partial u^D_v}
    - \frac{\partial S_{qm}}{ \partial E_{kl}} 
    \frac{\partial E_{kl}}{\partial u^D_v} 
    - \frac{\partial S_{qm}}{ \partial \mathscr{E}_{kl}} 
    \frac{\partial \mathscr{E}_{kl}}{\partial u^D_v}
    \bigg ) F_{im} \: dV.
\end{aligned}
\end{equation}
Differentiating equation \eqref{eq:BAM_residual} with respect to a nodal micro displacement gradient $\phi^G_{vw}$ yields
\begin{equation}
\begin{aligned}
    \mathbf{R}_{\phi,\phi}
    = \frac{\partial \big ( \mathbf{R}_{\phi} \big )^C_{ij}}{\partial \phi^G_{vw}} = &
    \int_V N^C_{,m} \bigg ( 
    F_{in} \bigg ( \frac{\partial M_{mnp}}{\partial \Gamma_{qrs}}
    \frac{\partial \Gamma_{qrs}}{\partial \phi^G_{vw}} \bigg ) \chi_{jp} 
    + F_{in} M_{mnp} \bigg ( \frac{\partial \chi_{jp} }{\partial \phi^G_{vw}} \bigg ) \bigg ) \\ &
    + N^C F_{jq} \bigg ( 
    \frac{\partial \Sigma_{qm} }{\partial \mathscr{E}_{kl}} \frac{\partial \mathscr{E}_{kl}}{\partial \phi^G_{vw}} 
    - \frac{\partial S_{qm} }{\partial \mathscr{E}_{kl}} 
    \frac{\partial \mathscr{E}_{kl}}{\partial \phi^G_{vw}}
    \bigg ) F_{im} \: dV.
\end{aligned}
\end{equation}

\subsection{Implementation and Verification}
\begin{figure}[htbp]
    \centering
    \includegraphics[width=0.9\linewidth]{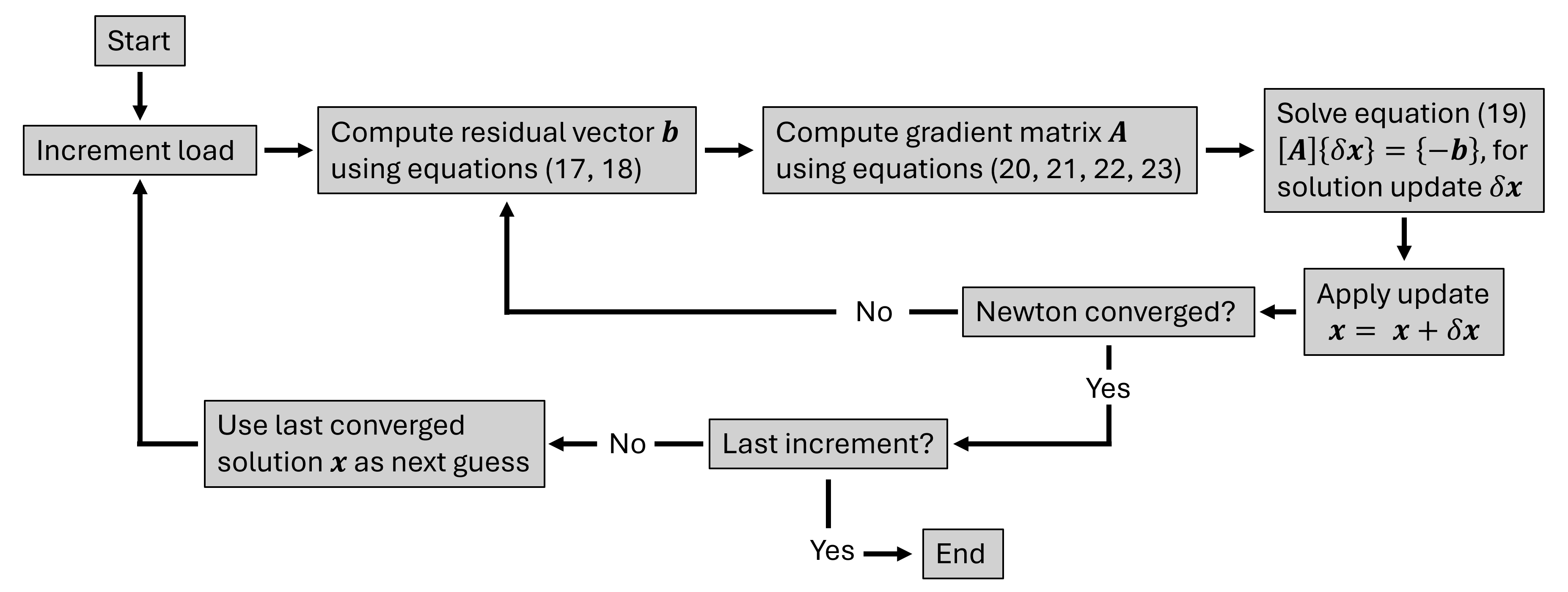}
    \caption{Linear load stepping algorithm used to aid convergence}
    \label{fig:load_stepping}
\end{figure}

The above residuals and their linearizations with respect to $u_{i}$ and $\phi_{ij}$ are implemented into MFEM \cite{andersonMFEM2021}.
To aid convergence at large strains, each problem is solved using the linear load stepping algorithm shown in figure \ref{fig:load_stepping}.
The desired load is divided into a set number of linearly spaced increments. 
The solution to each increment in load is obtained using Newton's method and used as the guess for the next increment.
Each linear system formed by equation \eqref{eq:LinearSystem} is solved using the UMFPACK direct solver \cite{davis2004UMFPACK}.
For a sufficiently small increment, this approach improves conditioning of the gradient matrix in equation \eqref{eq:LinearSystem} and improves convergence of Newton's method. 
The implementation is verified using the method of manufactured solutions on a unit square with analytic solution fields
\begin{equation} \label{eq:AnalyticalSolutions}
    u_{i} = 
    \begin{bmatrix}
        x^3 \\
        y^3 \\
    \end{bmatrix}
    \quad \text{and} \quad
    \phi_{ij} = 
    \begin{bmatrix}
        x^2 & x^2 + y^2 \\
        x^2 + y^2 & y^2 \\
    \end{bmatrix}.
\end{equation}
The solution field for $\phi_{ij}$ is chosen to be quadratic because it must contain nonzero second derivatives (first derivative taken to compute $\Gamma_{klm}$, second derivative taken to compute $m_{klm,k}$).
The displacement field is chosen to be cubic such that the displacement gradient $u_{i,j}$ is the same order polynomial as the micro displacement gradient $\phi_{ij}$.
Consequently, to approximate the solution fields in equation \eqref{eq:AnalyticalSolutions}, we define $\mathscr{V}^h$/$\delta^h$ and $\mathscr{W}^h$/$\zeta^h$ using cubic and quadratic Lagrange-interpolating shape functions respectively.
The exact solution values are applied as essential boundary conditions on each edge of the square, and the manufactured residual is applied as a forcing function within the domain.
The analytic terms of the forcing function are computed using SymPy \cite{SymPy} and for brevity, are not listed here.

Figures \ref{fig:u_mms_error} and \ref{fig:phi_mms_error} in \ref{app:MoMS_plots} show the error between the analytic and finite element solutions for the displacement and micro displacement gradient fields respectively.
\begin{figure}[htbp]
    \centering
    \includegraphics[width=0.6\linewidth]{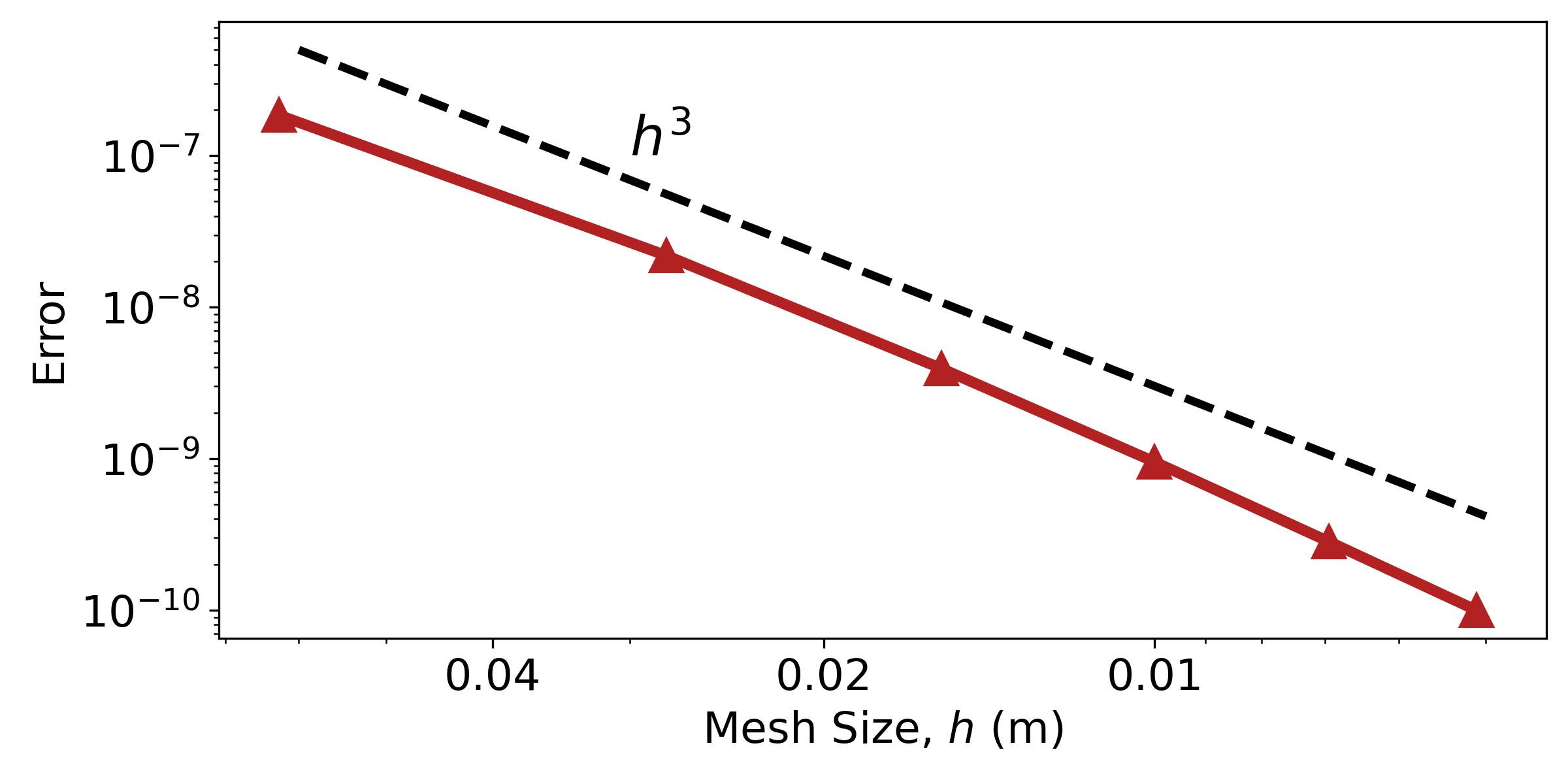}
    \caption{$h$-refinement convergence study for the method of manufactured solutions problem.}
    \label{fig:MoMS_convergence}
\end{figure}
The numerical integration schemes used in this implementation cannot exactly integrate an exponential.
Therefore, to further verify this implementation, we conducted an $h$-refinement convergence study on the method of manufactured solutions problem shown in figure \ref{fig:MoMS_convergence}.
Using quadratic elements with Lagrange polynomials the optimal $L_2$ error convergence rate for the linear, un-mixed elasticity problem assuming uniform refinement is three with respect to figure \ref{fig:MoMS_convergence}.
Due to the geometric and material nonlinearities considered in this problem, the observed convergence rate is satisfactory.

\section{Numerical Examples} \label{sec:NumericalExamples}
    We demonstrate the functionality of the model developed in this work on biaxial extension \cite{sun2005finite}, a contracting inclusion \cite{GrimmerDisplacementPropagationFibrous2018}, and a multi-axially loaded cylinder \cite{tyznik_length_2019}.
For comparison, we implemented the affine Fung model from Sun and Sacks \cite{sun2005finite} into MFEM \cite{andersonMFEM2021}.

\subsection{Material Properties}
Selecting the appropriate material properties to describe a micromorphic material remains one of the core challenges of the model.
The choice to alter the relative strain measure in this formulation enables better physical interpretability of many of the micromorphic material parameters. The functionality of different material parameters can best be understood by grouping them.
The $A_{klmn}$ tensor, for example, describes the exponential strain-dependent resistance to macroscale deformation.

The $B_{klmn}$ tensor describes a material's resistance to nonaffinity between the two scales of the micromorphic model.
The three material parameters that comprise $B_{klmn}$ in the case of isotropy are $\eta$, $\kappa$, and $\nu$.
$\eta$ describes the resistance to nonaffine volumetric deformations, that is differences between the macro and micro volume changes.
$\kappa$ and $\nu$ can best be interpreted by splitting the nonaffinity into symmetric and skew symmetric parts which results in
\begin{equation} \label{eq:eta_nu_rearrange}
    \nu \mathscr{E}_{kl} + \kappa \mathscr{E}_{lk}
    = \tfrac12 \left ( \nu + \kappa \right ) \left ( \mathscr{E}_{kl} + \mathscr{E}_{lk} \right ) 
    + \tfrac12 \left (\nu - \kappa \right ) \left ( \mathscr{E}_{kl} - \mathscr{E}_{lk} \right ).
\end{equation}
Equation \eqref{eq:eta_nu_rearrange} shows that $\nu + \kappa$ describes the resistance to nonaffine stretches and shears, while $\nu - \kappa$ describes resistance to nonaffine rotations.
To maintain a positive definite strain energy function, this tensor requires that $\kappa > \nu$.
However, we observe that in the limit where $\nu$ is only slightly less than $\kappa$, the resulting micro displacement gradient field is approximately symmetric.

The $C_{klmnpq}$ tensor describes the material's second-gradient stiffness which for an isotropic micromorphic continuum has eleven independent material parameters ($\tau_1$, $\tau_2$, $\tau_3$, etc.).
Each of these eleven material parameters brings an independent length scale into the model, though for specific values will result in a single intrinsic model length scale.
Of these, $\tau_3$, $\tau_7$, and $\tau_{10}$ have a clear physical interpretation, while the remaining eight are somewhat unclear.
$\tau_3$ captures the stiffness associated with spatial variations of the trace of the micro displacement gradient (micro dilatation).
It controls the length scale over which changes in volumetric deformation happen.
$\tau_7$ and $\tau_{10}$ can be best understood by writing the respective terms of the double stress in terms of gradients of the symmetric and skew symmetric portions of the micro displacement gradient which yields
\begin{equation} \label{eq:tau_rearrange}
    \tau_7 \Gamma_{lmk} + \tau_{10} \Gamma_{mlk}
    = \tfrac12 \left ( \tau_7 + \tau_{10} \right ) \left ( \Gamma_{lmk} + \Gamma_{mlk} \right ) 
    + \tfrac12 \left ( \tau_7 - \tau_{10} \right ) 
    \left ( \Gamma_{lmk} - \Gamma_{mlk} \right ).
\end{equation}
Equation \eqref{eq:tau_rearrange} shows that $\tau_7 + \tau_{10}$ is the stiffness associated with spatial variations in the micro stretches and shears, while $\tau_7 - \tau_{10}$ is the stiffness associated with spatial variations of micro rotations.
It is worth noting that the inequalities proposed by Smith \cite{smith1968inequalities} require that $\tau_{7} > \tau_{10}$ for the strain energy to remain positive definite.
This inequality remains valid for this formulation because the positive definiteness of $C_{klmnpq}$ is independent of the other three material tensors.

Lastly, the $D_{klmn}$ tensor describes the energetic coupling between nonaffinity and the macroscale deformation.
Nonzero values of $\sigma$ and $\tau$, in the absence of higher-order gradients $\phi_{ij,k}$, result in a softer effective stiffness of the micromorphic model.
To understand why this is the case, consider the following argument.
If $\phi_{ij,k} = 0$, then the Helmholtz free energy in equation \eqref{eq:Helmholtz} reduces to
\begin{equation*}
    \rho_0 \psi
    = \frac{a}{2} \big ( \exp \big ( E_{kl} A_{klmn} E_{mn} \big ) - 1 \big )
    + \tfrac{1}{2} \mathscr{E}_{kl} B_{klmn} \mathscr{E}_{mn}
    + E_{kl} D_{klmn} \mathscr{E}_{mn}.
\end{equation*}
and the balance of angular momentum in equation \eqref{eq:BAM} (assuming no body couples) reduces from
\begin{equation*}
    m_{kij,k} + \sigma_{ji} - s_{ji} + \rho \Theta_{ij} = 0
    \quad \text{to} \quad
    \sigma_{ji} = s_{ji}.
\end{equation*}
Since $\sigma_{ij}$ and $s_{ij}$ are mapped to $S_{ij}$ and $\Sigma_{ij}$ respectively
by the same Piola transform in equation \eqref{eq:PiolaTransforms}, this is equivalent to $S_{ij} = \Sigma_{ij}$. 
This places a constraint on $\mathscr{E}_{ij}$, which can be seen by subtracting \eqref{eq:SymmetricStressDefinition} from \eqref{eq:UnsymmetricStressDefinition} to obtain
\begin{equation*}
    S_{kl} - \Sigma_{kl}
    = \frac{\partial(\rho_0\psi)}{\partial \Psi_{kl}}
    - \left( \frac{\partial(\rho_0\psi)}{\partial \Psi_{kl}}
           + \frac{\partial(\rho_0\psi)}{\partial \Psi_{lk}} \right)
    = - \frac{\partial(\rho_0\psi)}{\partial \Psi_{lk}} = 0 .
\end{equation*}
Since $\mathscr{E}_{ij} = \mathscr{C}_{ij} - \Psi_{ij}$ in this formulation, the chain rule gives
\begin{equation*}
    \frac{\partial(\rho_0\psi)}{\partial\Psi_{kl}}
 = -\frac{\partial(\rho_0\psi)}{\partial\mathscr{E}_{kl}}
\end{equation*}
which leads to the constraint
\begin{equation*}
    \frac{\partial(\rho_0\psi)}{\partial \mathscr{E}_{kl}}
    = B_{klmn} \mathscr{E}_{mn} + E_{mn} D_{mnkl} = 0
    \quad \rightarrow \quad
    \mathscr{E}^*_{pq} = - B^{-1}_{pqkl} D_{mnkl} E_{mn},
\end{equation*}
where $B^{-1}_{pqkl} B_{klmn} = \delta_{pm}\delta_{qn}$.
With $E_{ij} = \tfrac12(\mathscr{C}_{ij}-\delta_{ij})$ and
$\mathscr{E}_{ij} = \mathscr{C}_{ij} - \Psi_{ij}$,
\begin{equation*}
    2\frac{\partial(\rho_0\psi)}{\partial \mathscr{C}_{kl}}
    = a A_{klmn} E_{mn} \exp \big ( E_{pq} A_{pqrs} E_{rs} \big ) + D_{klmn}\mathscr{E}_{mn}
    + 2\frac{\partial(\rho_0\psi)}{\partial \mathscr{E}_{mn}}
    \frac{\partial \mathscr{E}_{mn}}{\partial \mathscr{C}_{kl}},
\end{equation*}
where the last term vanishes under the constraint. Both stresses
therefore reduce to
\begin{equation*}
\begin{aligned}
    S_{kl} = \Sigma_{kl}
    = 2\frac{\partial(\rho_0\psi)}{\partial \mathscr{C}_{kl}}
    & = a A_{klmn} E_{mn} \exp \big ( E_{pq} A_{pqrs} E_{rs} \big ) + D_{klpq}\mathscr{E}^*_{pq}
    \\ & = \big( a A_{klmn} \exp \big ( E_{pq} A_{pqrs} E_{rs} \big ) - D_{klpq} B^{-1}_{pqrs} D_{mnrs} \big) E_{mn}.
\end{aligned}
\end{equation*}
The effective stiffness of the micromorphic model for nonzero $\sigma$ and $\tau$ is therefore
\begin{equation} \label{eq:EffectiveStiffness}
    K_{klmn} = a A_{klmn} \exp \big ( E_{pq} A_{pqrs} E_{rs} \big ) - D_{klpq} B^{-1}_{pqrs} D_{mnrs}.
\end{equation}
This argument formalizes the conclusion that $\sigma$ and $\tau$ describe material softening due to nonaffinity.
Since the effective stiffness $K_{klmn}$ is quadratic in $\sigma$ and $\tau$, the softening effects are independent of their respective sign.

The physical interpretability of many of the micromorphic material parameters allows us to establish values based on known deformation mechanisms of fibrous materials.
First we determine the macroscale material properties, $a$ and $A_{1-6}$, using a nonlinear least squares regression in SciPy \cite{SciPy} to the data extracted from Sun and Sacks \cite{sun2005finite}, which consists of sixty stress-strain states.
The best-fit properties show excellent agreement with $R^2 = 0.99$.

We assume that the micro displacement gradient describes the average deformation of a representative volume element (RVE).
On average, we expect that as a large network deforms, RVE-sized portions of the network will shear as opposed to rotate, which is more of a fiber-level kinematic response. Therefore we compute $\kappa = a(A_1 + A_2 + A_4/2)/6$, which represents an average isotropic shear modulus, and $\eta = a A_3$, which represents the effective Lam\'e constant.
Both of these interpretations apply to the approximately linear, toe region of the stress-strain curve.
We then take $\nu = 0.8 \kappa$, which makes the model stiffer to stretches and shears while softer with respect to rotations.
Due to the symmetries of the problems we investigate, this choice of $\nu$ is inconsequential.

We introduce a single intrinsic length scale to the micromorphic model by setting $\tau_3 = l^2 \eta$, $\tau_7 = l^2 \kappa$, and $\tau_{10} = l^2 \nu$ where $l = 1$ mm.
The remaining eight material properties in $C_{klmnpq}$, $\sigma$, and $\tau$ are taken to be zero.
For the cylinder problem in 3-D, the remaining fifteen ($A_{7-21}$) of the twenty-two total Fung-exponential material properties are then taken to be equivalent to one of the planar directions, an average of both, or zero (as is the case for $A_8$, $A_9$, and $A_{17}$).
With the exceptions of $\tau_3$, $\tau_7$ and $\tau_{10}$, which are used to control the implicit length scale of the model, the same set of material properties is used in all three numerical examples and listed in Table \ref{tab:MaterialProperties}.
The affine model from Sun and Sacks uses $a$ and $A_{1-6}$ in from Table \ref{tab:MaterialProperties}.
\begin{table}[htbp]
  \centering
  \small
  \caption{Material properties used in the numerical examples (material frame).}
  \label{tab:MaterialProperties}
  \begin{tabular}{@{} l c @{\hspace{1.5em}} l c @{\hspace{1.5em}} l c @{}}
    \toprule
    Property & Value & Property & Value & Property & Value \\
    \midrule
    $a$ (kPa) & 2.32 & 
    $A_1$ & 71.55 & 
    $A_2$ & 55.64 \\
    $A_3, A_{11}, A_{12}$ & 10.91 & 
    $A_4, A_{13}, A_{18}$ & 65.0 & 
    $A_5, A_{14}, A_{19}$ & 2.45 \\
    $A_6, A_{15}, A_{20}$ & 23.62 & 
    $A_7, A_{16}, A_{21}$ & 13.14 & 
    $A_{10}$ & 63.6 \\
    $\eta$ (kPa)   & 25.31 & 
    $\nu$ (kPa) & 49.4 & 
    $\kappa$ (kPa) & 61.75 \\
    $\tau_3$ (kPa$\cdot$mm$^2$) & 25.31 & 
    $\tau_7$ (kPa$\cdot$mm$^2$) & 61.75 & 
    $\tau_{10}$ (kPa$\cdot$mm$^2$) & 49.4 \\
    \bottomrule
  \end{tabular}
\end{table}

\subsection{Boundary Conditions}
Each of the three following problems uses essential micro displacement gradient boundary conditions, the values of which are determined by using what is known about the displacement field to minimize the energy added to the system by the micro displacement gradient.
The Helmholtz free energy function in equation \eqref{eq:Helmholtz} is minimized when both $\mathscr{E}_{ij}$ and $\Gamma_{ijk}$ are zero, as only the term corresponding to the Green-Lagrange strain remains nonzero.
Consequently, we can minimize the additional energy injected into the domain by prescribing values of the micro displacement gradient $\phi_{ij}$ that cause the relative strain $\mathscr{E}_{ij}$ to be zero at the boundary.
To correctly apply this method, all components of the displacement gradient at the boundary must be known a priori, which is generally not the case.

However, for both the contracting inclusion and cylinder problems, we can approximate the displacement gradient by differentiating the spatially-varying displacement boundary conditions to obtain an approximate displacement gradient $u_{i,j}^a$.
This approximation cannot capture gradients normal to the boundary surface, because the displacement essential boundary conditions are defined only as a function of the spatial coordinates on the boundary surface.
However, this method does result in smooth field values near the boundary, whereas taking $\phi_{ij}$ creates a boundary layer effect.
In the case of the biaxial extension problem, which considers uniformly distributed tractions on each boundary as opposed to essential displacement boundary conditions, all components of the micro displacement gradient are set to zero.

\subsection{Biaxial Extension}
\begin{figure}[htbp]
    \centering
    \begin{subfigure}[b]{0.4\textwidth}
        \centering
        \includegraphics[width=\textwidth]{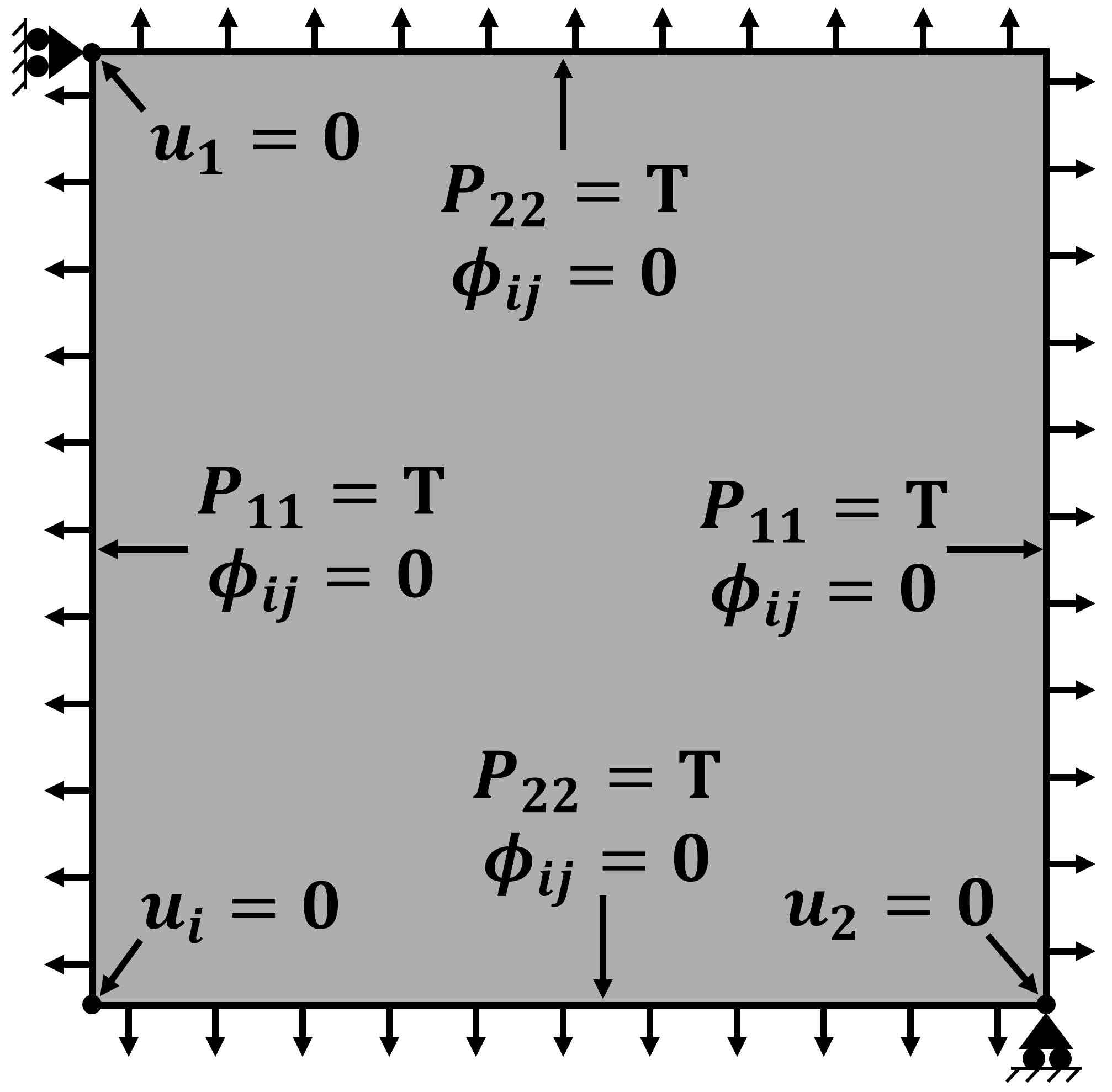}
        \caption{Force-controlled biaxial extension of a 25 mm square}
        \label{fig:BiaxialSchematic}
    \end{subfigure}
    \hspace{4em}
    \begin{subfigure}[b]{0.4\textwidth}
        \centering
        \includegraphics[width=\textwidth]{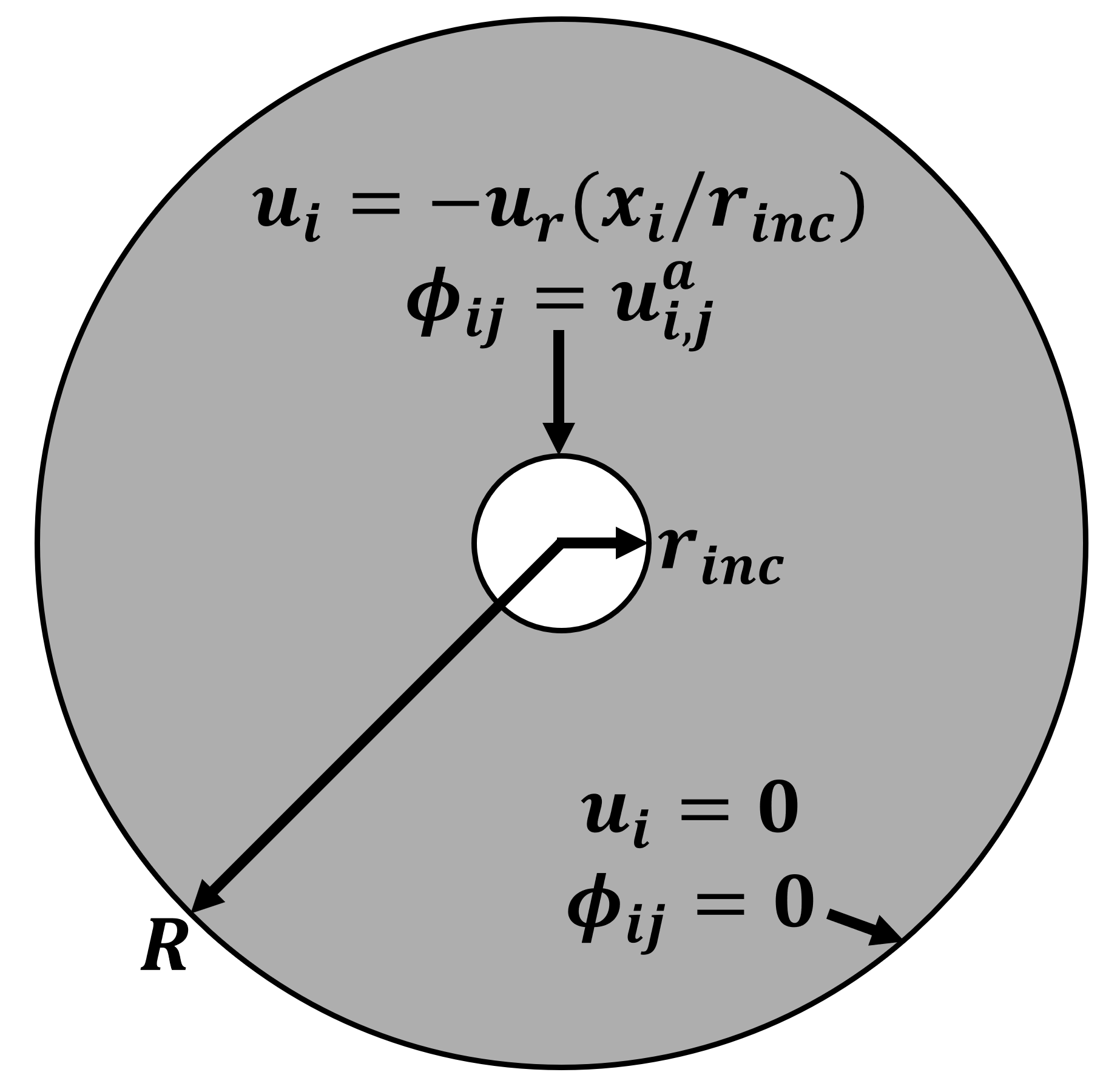}
        \caption{Contracting inclusion in a far field ($R$ = 1000 $r_{inc}$)}
        \label{fig:InclusionSchematic}
    \end{subfigure}
    \caption{Geometry and boundary conditions for 2-D problems}
\end{figure}

One of the key material behaviors of fibrous biological materials is exponential strain stiffening \cite{parvez2023stiffening, picu2022network, tong1976stress, sun2005finite}.
The extension of the Fung-type exponentially strain-stiffening material model from \cite{sun2005finite} to include micromorphic kinematics must agree with their empirical stress-strain data for heart valve heterograft tissues.
To evaluate agreement, we simulate biaxial extension of a 25 mm by 25 mm square where uniformly distributed normally outward PK1-type tractions ranging from 12.5 kPa to 1 MPa are applied to the boundaries as shown in Figure \ref{fig:BiaxialSchematic}.
Minimal displacement boundary conditions are used to eliminate rigid body modes by fixing the bottom left corner completely, the top left corner with respect to the horizontal $X_1$ direction, and the bottom right corner with respect to the vertical $X_2$ direction.
The micro displacement gradient is set to zero on each of the boundary surfaces, as the displacement of each square face does not significantly vary tangentially on the surface.
The method of traction application differs from that used by Sun and Sacks, which considered that the traction is distributed as four point-wise loads along each edge of the square.
However, by Saint-Venant's principle, the method of application is inconsequential because stress-strain data is obtained by averaging a 5 mm by 5 mm square in the center of the domain.
This averaging approach is used in Sun and Sacks to eliminate boundary effects from the point-wise loads, and is retained here for consistency.
\begin{figure}[htbp]
    \centering
    \includegraphics[width=0.65\textwidth]{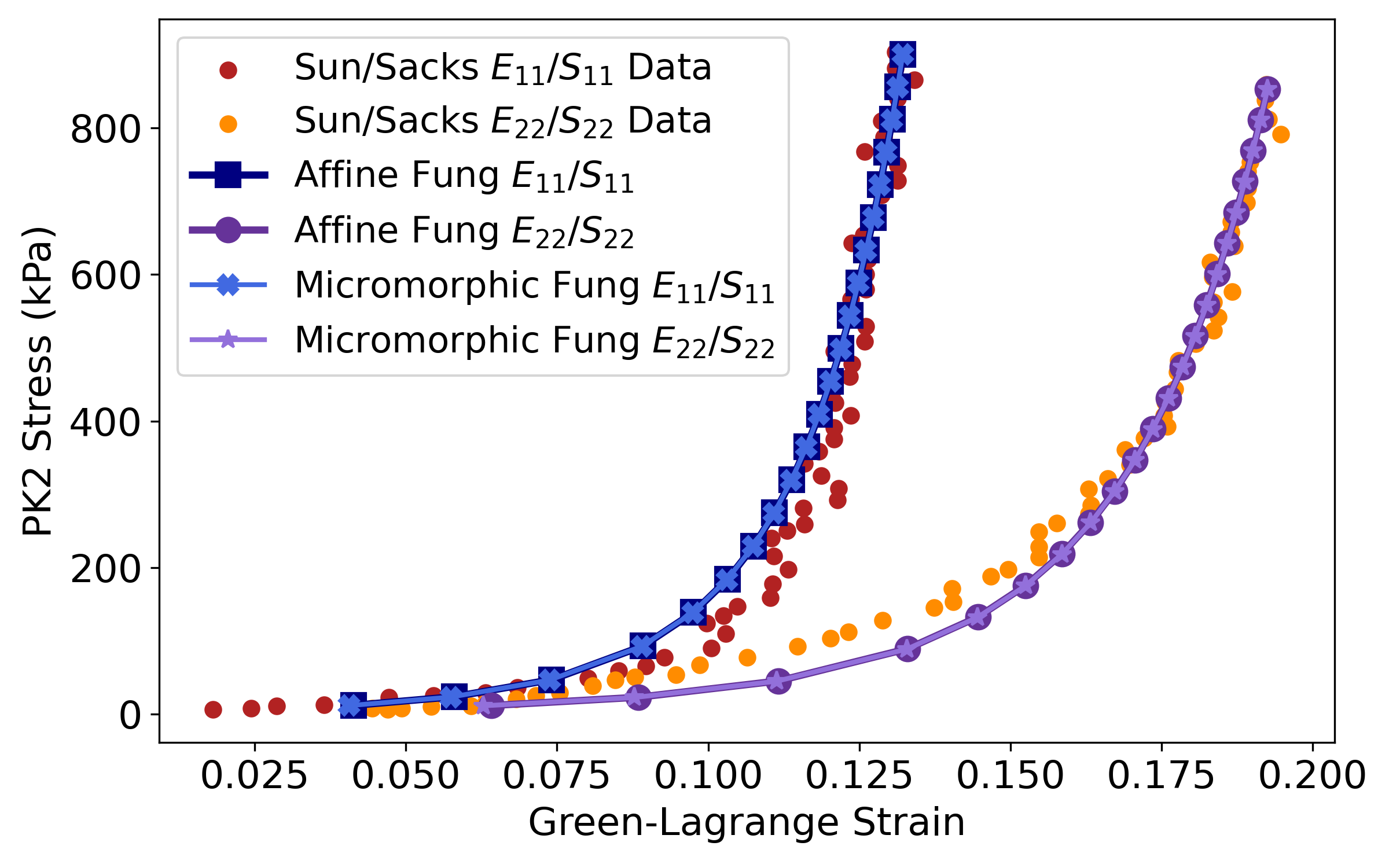}
    \caption{Experimental, affine Fung, and micromorphic Fung biaxial stress-strain curves.}
    \label{fig:StressStrainComparison}
\end{figure}
The resulting stress-strain curves for the two normal components are shown in figure \ref{fig:StressStrainComparison} for the affine Fung, micromorphic Fung, and empirical data extracted from Sun and Sacks \cite{sun2005finite}.
It is clear that empirical data, affine, and micromorphic Fung solutions concur.

\begin{figure}[htbp]
    \centering
    \begin{subfigure}[b]{0.48\textwidth}
        \centering
        \includegraphics[width=\textwidth]{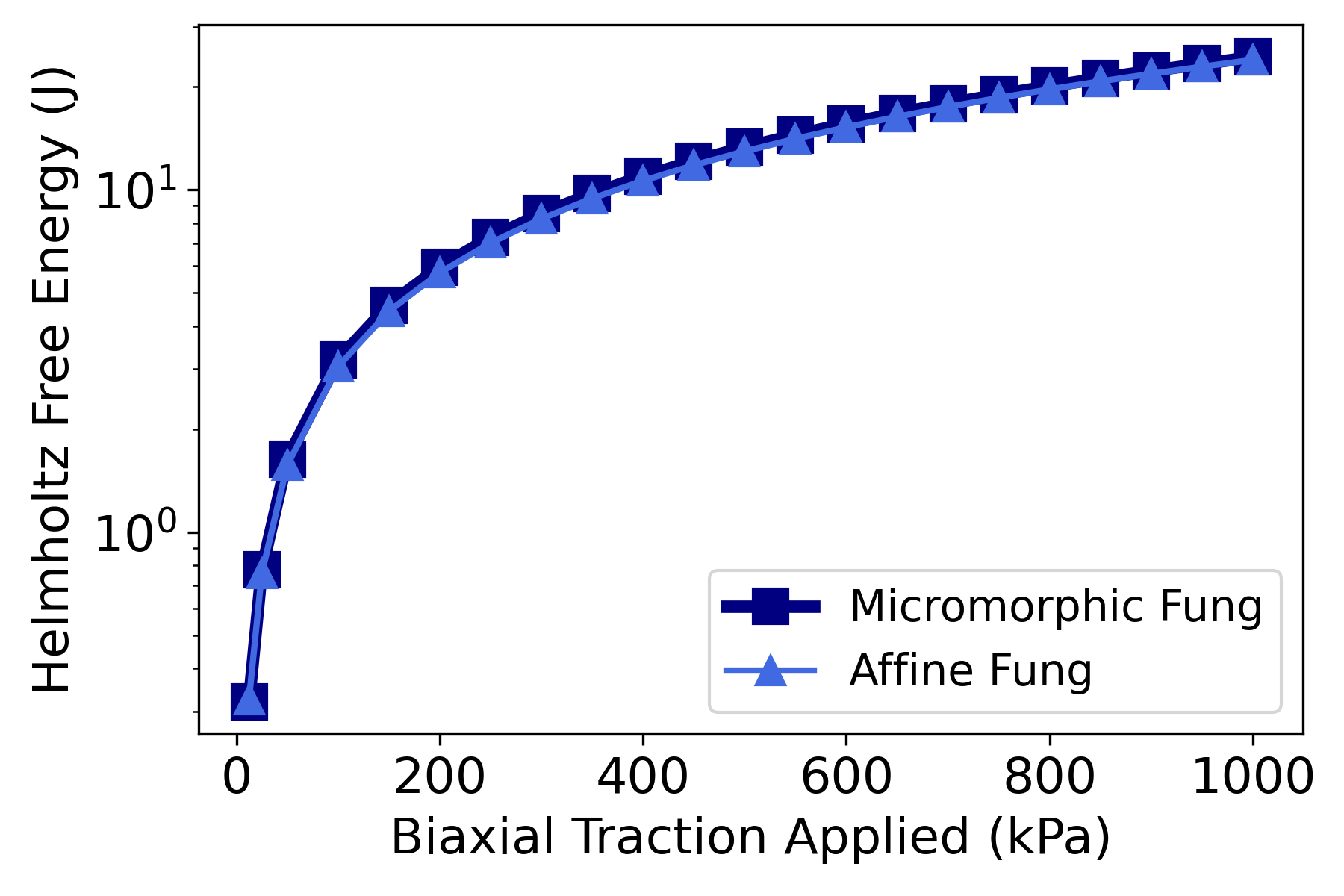}
        \caption{Biaxial extension}
        \label{fig:BiaxialHelmholtzEnergy}
    \end{subfigure}
    \hspace{1em}
    \begin{subfigure}[b]{0.48\textwidth}
        \centering
        \includegraphics[width=\textwidth]{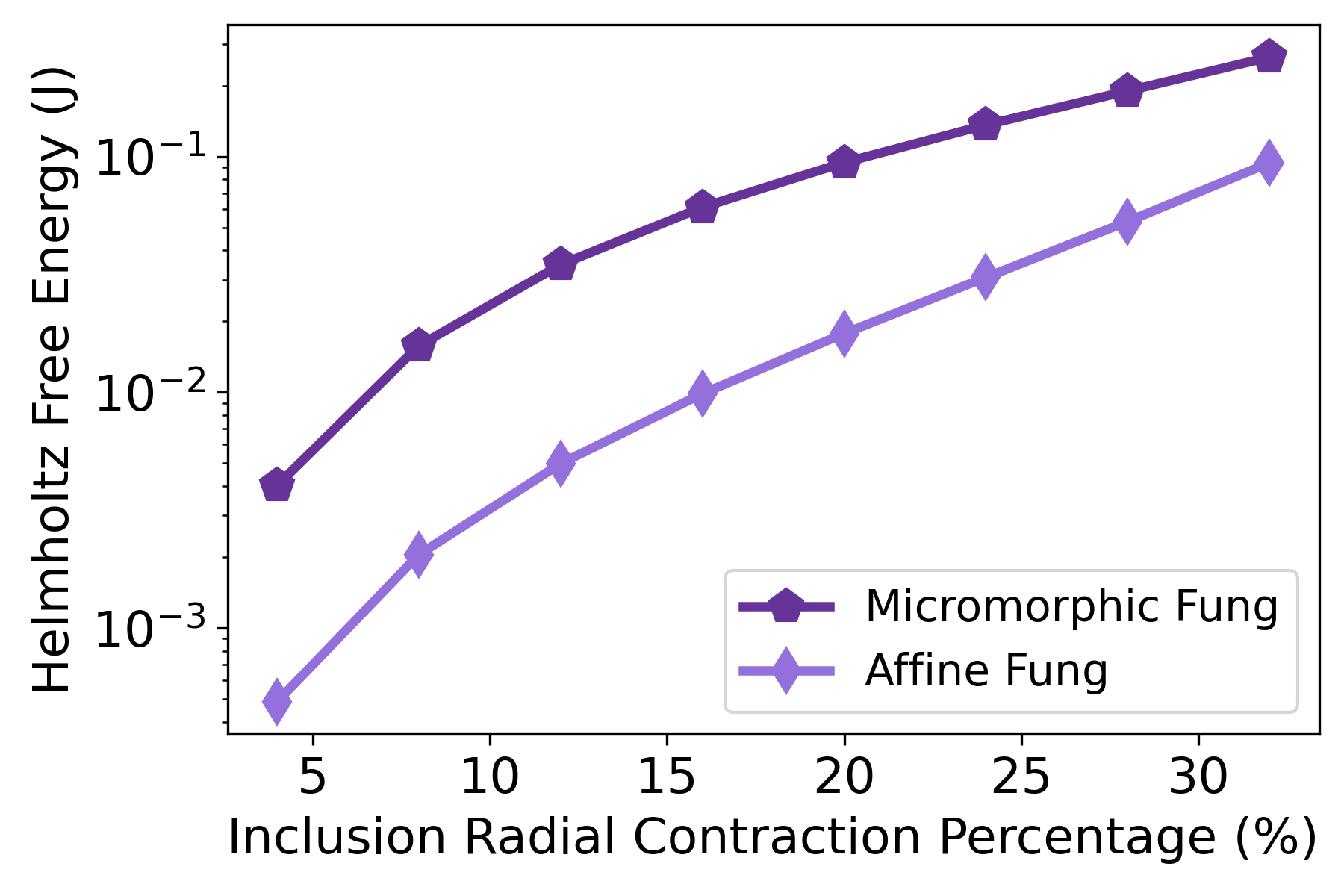}
        \caption{Contracting inclusion}
        \label{fig:InclusionHelmholtzEnergy}
    \end{subfigure}
    \caption{Helmholtz free energy comparisons between the affine and micromorphic Fung models.}
\end{figure}

For each of the applied tractions we compare the Helmholtz free energy for the affine and micromorphic Fung models which is shown in figure \ref{fig:BiaxialHelmholtzEnergy}.
We observe that the affine and micromorphic solutions have approximately the same Helmholtz free energy for a given traction applied, which is expected because the biaxial extension contains minimal higher-order gradients which arise exclusively due to the anisotropy of the Fung exponential.

\subsection{Contracting Inclusion}
The addition of micromorphic kinematics to the anisotropic Fung-exponential material model is motivated by the first regime of fibrous material behavior where bending dominates the strain-energy and nonlocal fiber interactions occur.
Grimmer and Notbohm showed that a contracting inclusion within a fiber network results in a radial displacement field that decays slower than linear elasticity, which they conclude is due to a combination of fiber-alignment and nonlinearity due to compression weakening \cite{GrimmerDisplacementPropagationFibrous2018}.
The affine Fung-exponential model presented in Sun and Sacks \cite{sun2005finite} is capable of recovering the nonlocal displacement decay at large contractions by modeling fiber alignment as an exponentially stiffening continuum, but cannot do so for small contractions.
However, the micromorphic Fung model can capture small-strain nonlocality because it considers higher-order gradients ($\phi_{ij,k}$).

To illustrate this we set up a planar inclusion with an inclusion radius 1 mm and outer radius of 1 m to minimize far-field boundary effects.
The inclusion is radially contracted at various magnitudes from 4 \% to 32 \%, which gives rise to the displacement boundary conditions 
\begin{equation} \label{eq:Inclusion_u}
    u_i = \frac{-c r_{inc}}{\sqrt{x_1^2 + x_2^2}} 
    \begin{bmatrix}
        x_1 \\
        x_2 \\
    \end{bmatrix}
\end{equation}
where $c$ is the contraction percentage expressed as a decimal and $x_1$, $x_2$ are the cartesian coordinates with respect to the center of the inclusion.
Essential boundary conditions for the micro displacement gradient $\phi_{ij}$ are obtained by differentiating the displacement field in equation \eqref{eq:Inclusion_u} to obtain the approximate displacement gradient $u_{i,j}^a$ which yields
\begin{equation} \label{eq:Inclusion_phi}
  \phi_{ij} 
  = \frac{-c r_{inc}}{(x_1^2 + x_2^2)^{3/2}}
  \begin{bmatrix}
    x_2^{2} & -x_1 x_2 \\
    -x_1 x_2 & x_1^{2}
  \end{bmatrix}.
\end{equation}
All contracting inclusion simulations use the material properties provided in table \ref{tab:MaterialProperties} with the exception of $\tau_3$, $\tau_7$, and $\tau_{10}$ which are used to set the intrinsic length scale of the micromorphic model via $\tau_3 = \eta l^2$, $\tau_7 = \kappa l^2$, and $\tau_{10} = \nu l^2$ where $l$ is varied from $0.0625 r_{inc}$ to $2 r_{inc}$.

\begin{figure}[htbp]
    \centering
    \begin{subfigure}[b]{0.49\textwidth}
        \centering
        \includegraphics[width=\textwidth]{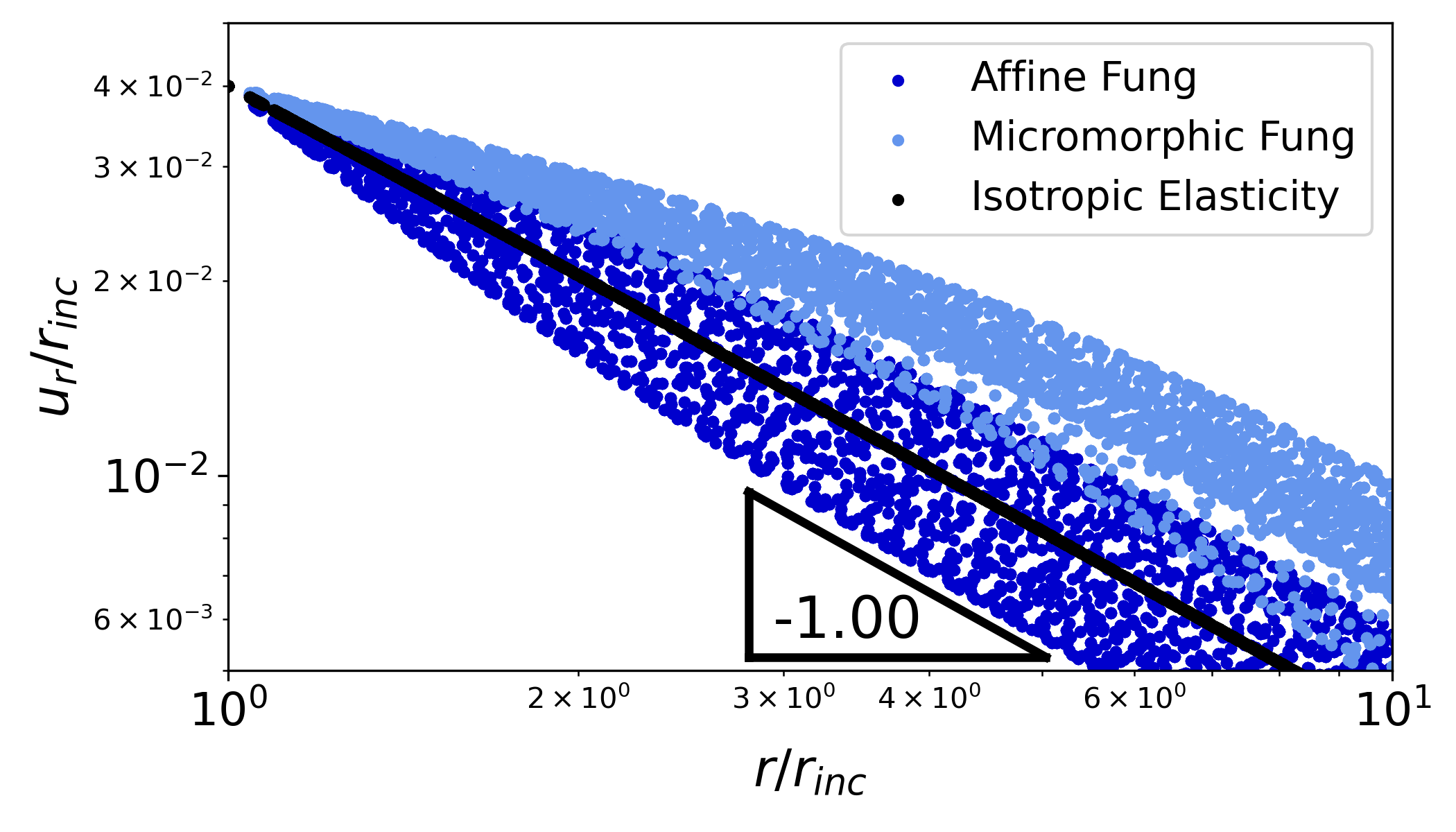}
        \vspace{-2em}
        \caption{4 \% inclusion contraction}
        \label{fig:AMcomp4pcnt}
    \end{subfigure}
    \hfill
    \begin{subfigure}[b]{0.49\textwidth}
        \centering
        \includegraphics[width=\textwidth]{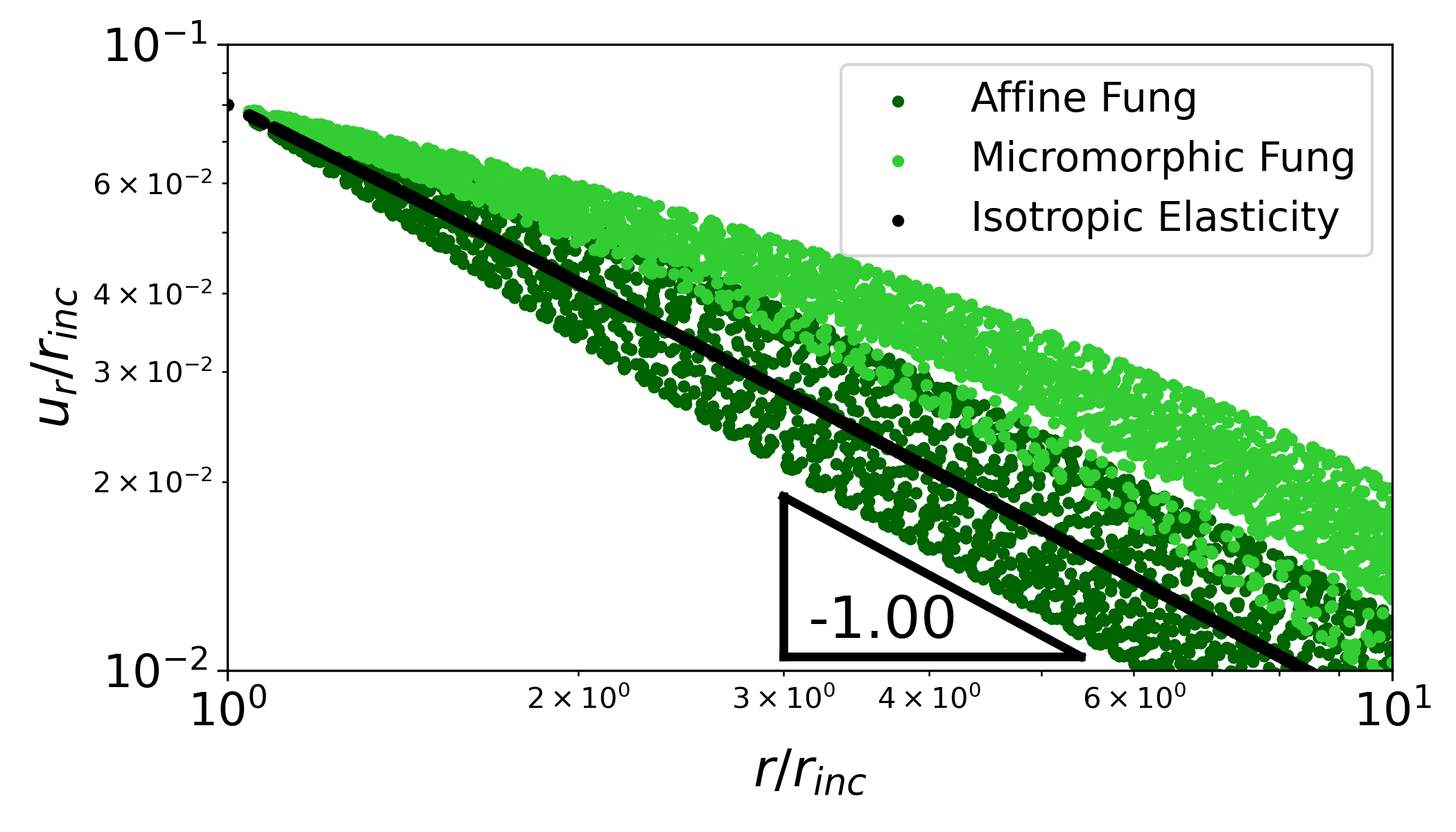}
        \vspace{-2em}
        \caption{8 \% inclusion contraction}
        \label{fig:AMcomp8pcnt}
    \end{subfigure}

    \vskip\baselineskip
    
    \begin{subfigure}[b]{0.49\textwidth}
        \centering
        \includegraphics[width=\textwidth]{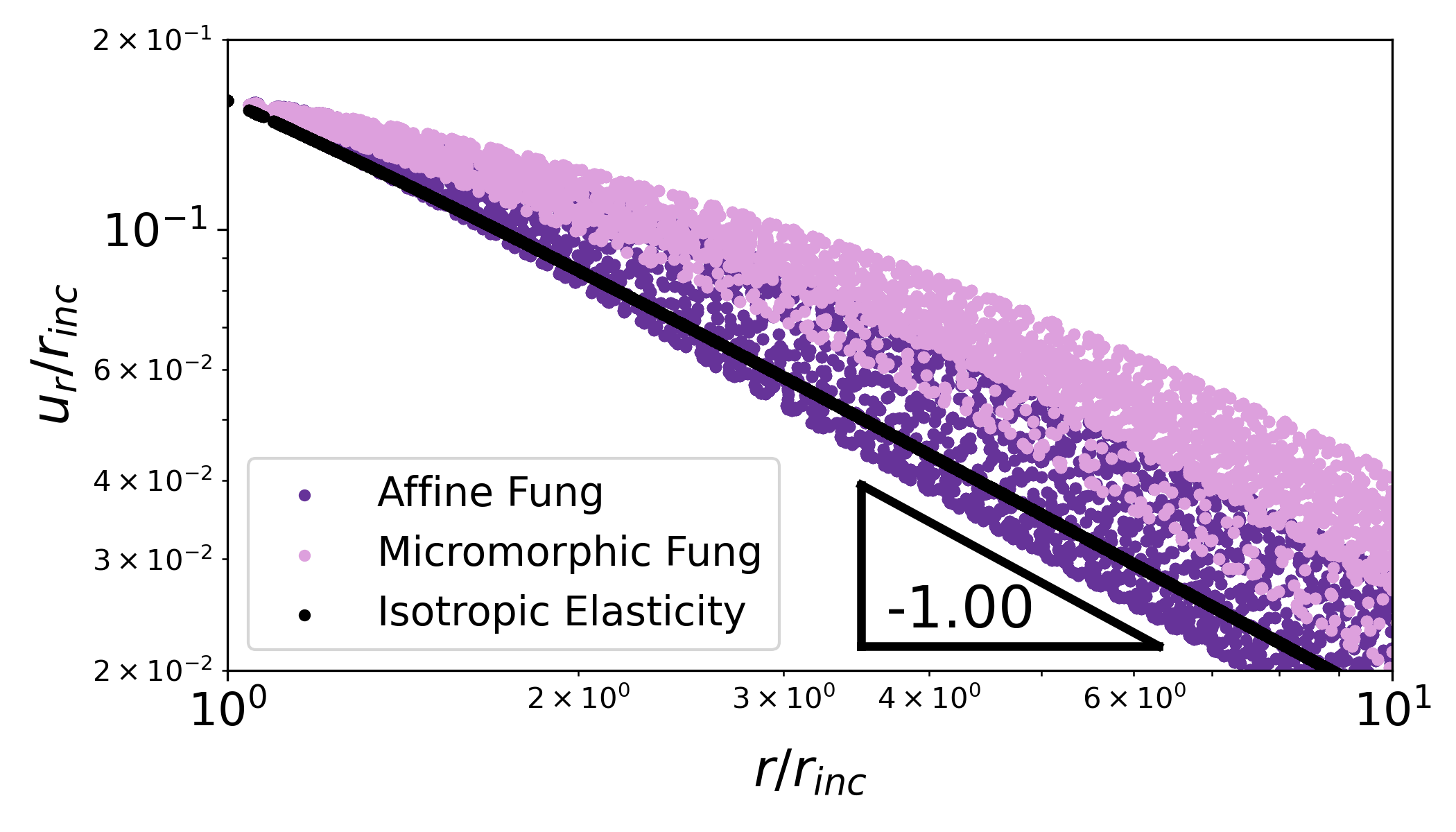}
        \vspace{-2em}
        \caption{16 \% inclusion contraction}
        \label{fig:AMcomp16pcnt}
    \end{subfigure}
    \hfill
    \begin{subfigure}[b]{0.49\textwidth}
        \centering
        \includegraphics[width=\textwidth]{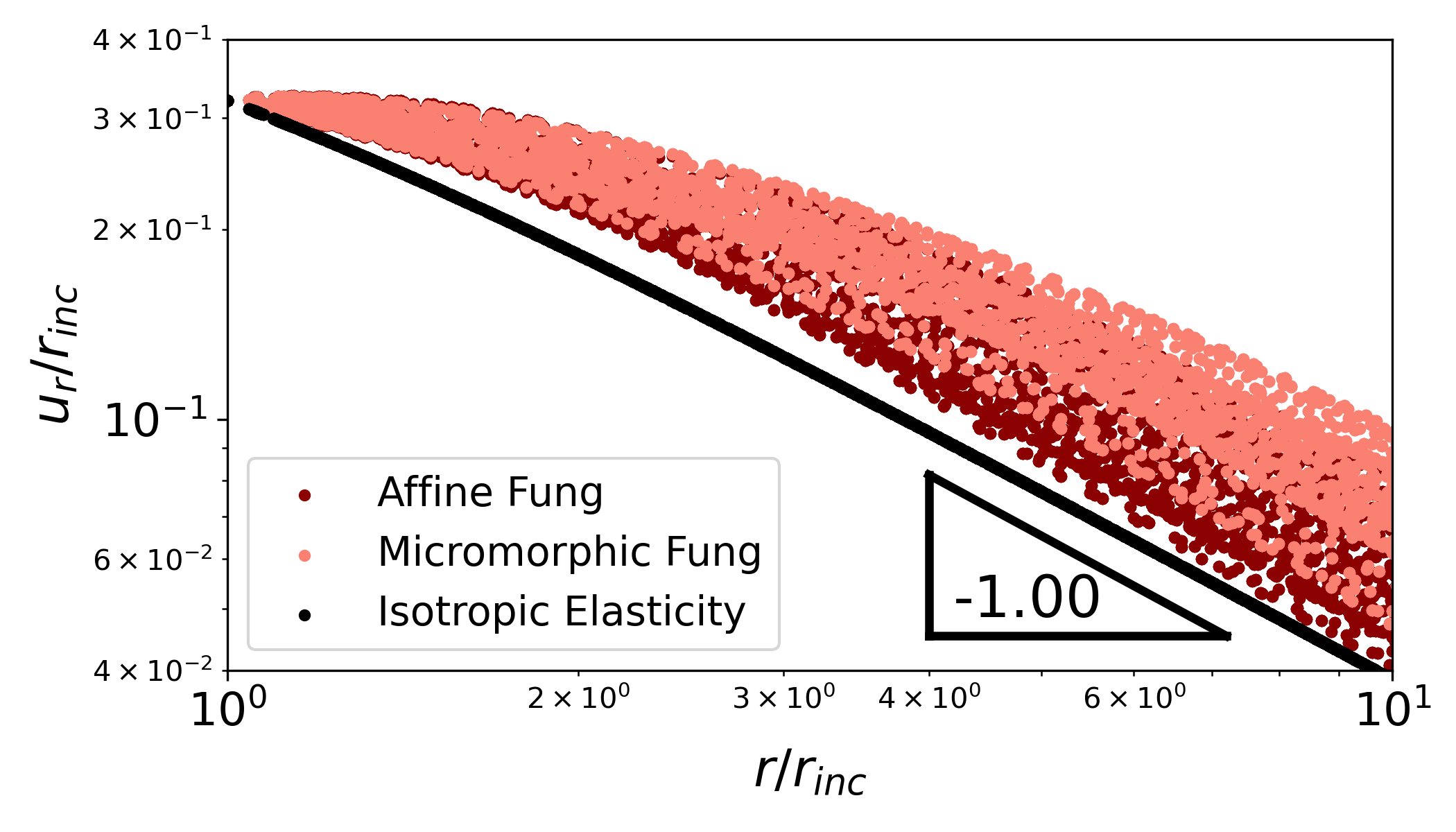}
        \vspace{-2em}
        \caption{32 \% inclusion contraction}
        \label{fig:AMcomp32pcnt}
    \end{subfigure}

    \caption{Comparison between the affine and micromorphic Fung models as a function of inclusion contraction}
    \label{fig:AffineMicromorphicComparisons}
\end{figure}

Figure \ref{fig:AffineMicromorphicComparisons} shows the differences between the affine and micromorphic Fung solutions when the intrinsic length scale of the micromorphic model is 1 mm for 4 \%, 8 \%, 16 \%, and 32 \% contraction.
Figure \ref{fig:AffineMicromorphicComparisons} shows that as the inclusion is progressively contracted, the nonlocality of the micromorphic portion has less of an effect on the solution.
At 4 \%, 8 \%, and 16 \% contraction, the micromorphic Fung model has a smaller slope magnitude (displacement decay is slower), and propagates that slope further into the domain than the affine solution.
However, at 32 \% contraction the differences between the affine and micromorphic solutions do not significantly differ.
This result is anticipated, as the exponential portion of the Helmholtz free energy in equation \eqref{eq:Helmholtz} will dominate when strains are large.
Figure \ref{fig:AMcomp32pcnt} shows radial displacement values that slightly exceed those at the inclusion surface, which arise due to the sign-dependent anisotropic shear/normal strain coupling terms (i.e. $2 A_5 E_{12} E_{11}$ and $2 A_6 E_{12} E_{22}$) in the exponential.
We note that the best-fit material properties are only empirically validated to 20 \% strain, and since contracting the inclusion by 32 \% results in strains larger than that, this result may not be physically accurate.
Nonetheless, this effect was observed in Grimmer and Notbohm \cite{GrimmerDisplacementPropagationFibrous2018}, where the maximum radial displacement was 0.34 mm despite contracting the inclusion by 0.32 mm.

\begin{figure}[htbp]
    \centering
    \begin{subfigure}[b]{0.48\textwidth}
        \centering
        \includegraphics[width=\textwidth]{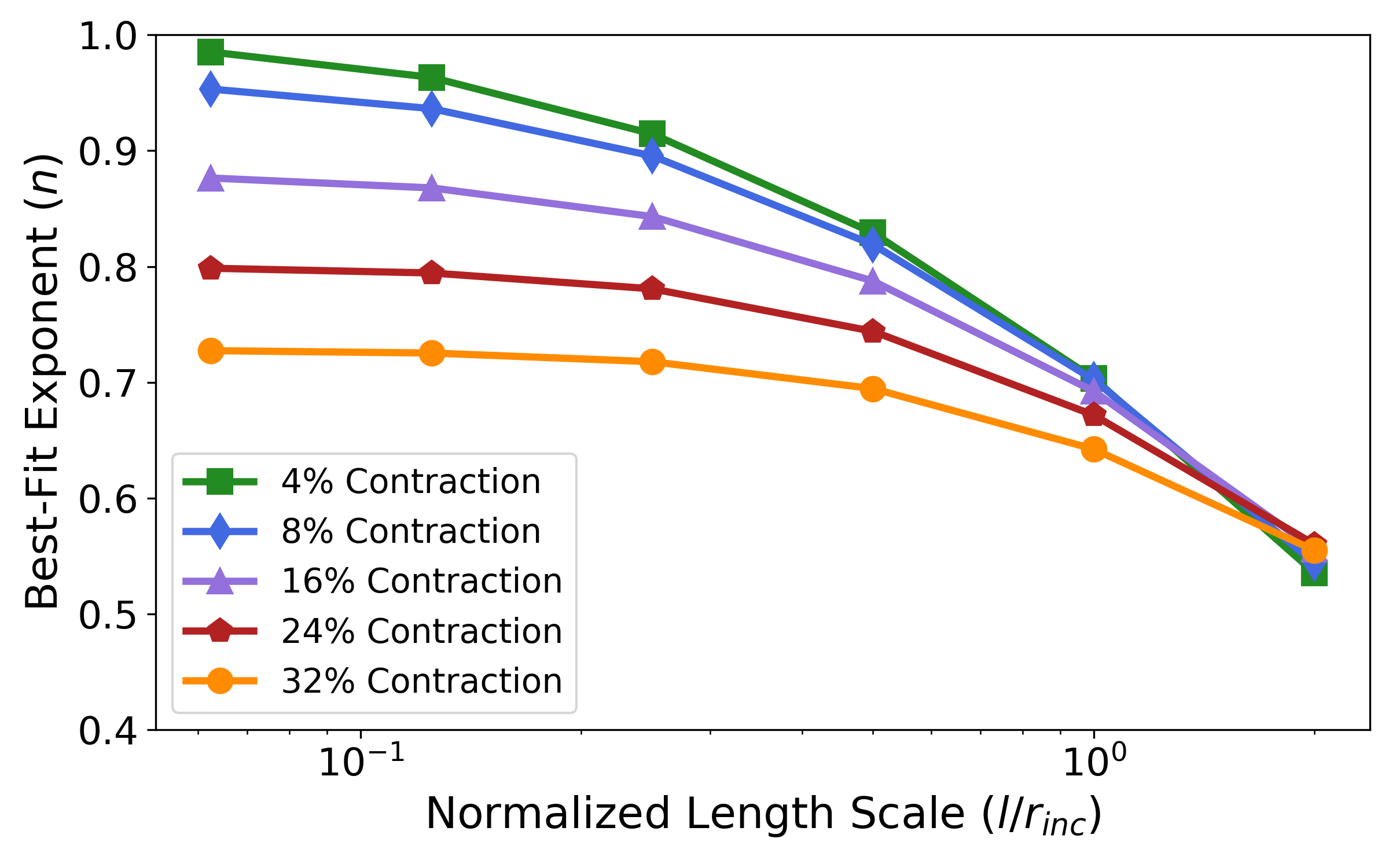}
        \caption{Best-fit exponent as a function of contraction and length scale}
        \label{fig:ExponentComparison}
    \end{subfigure}
    \hspace{1em}
    \begin{subfigure}[b]{0.48\textwidth}
        \centering
        \includegraphics[width=\textwidth]{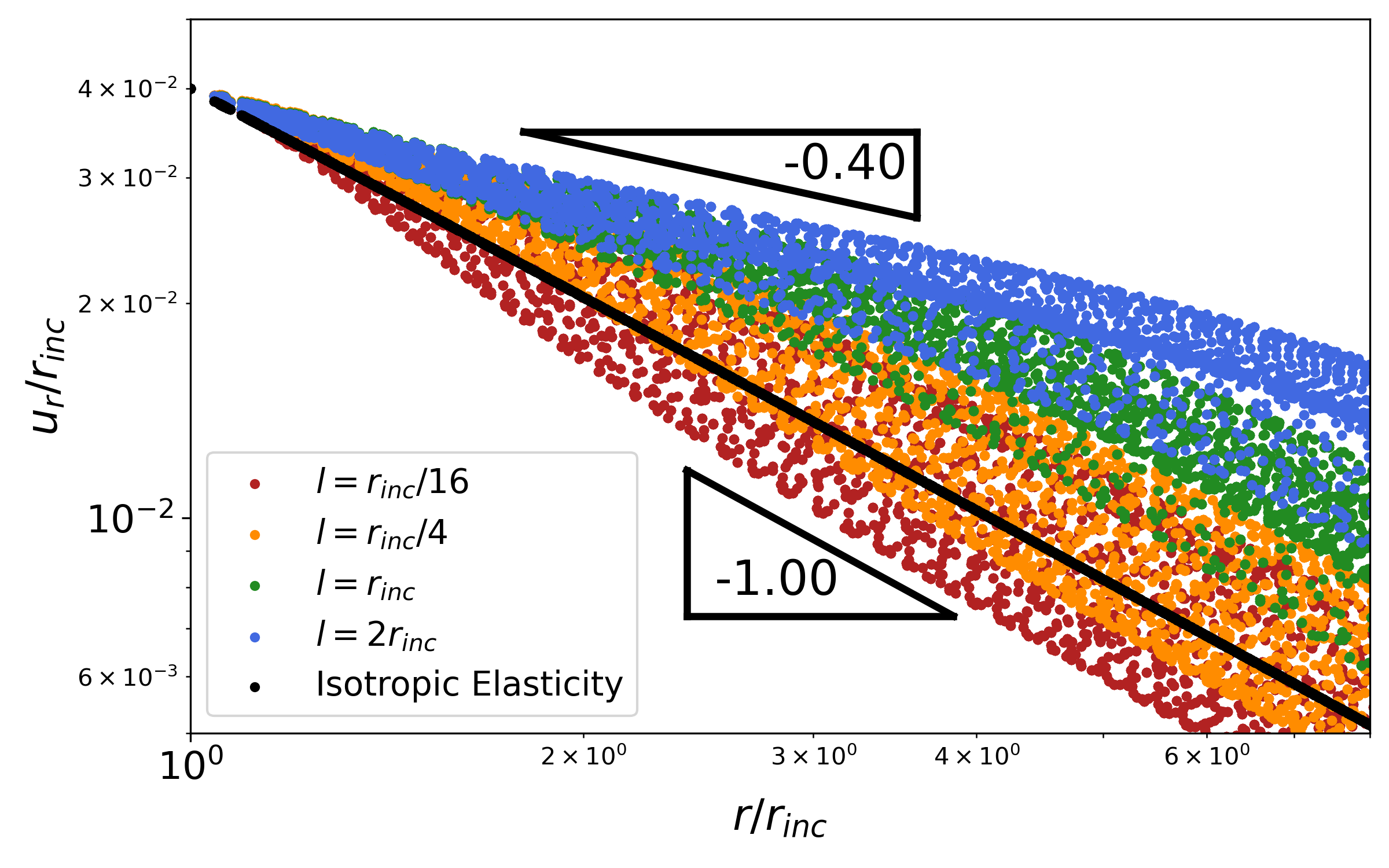}
        \caption{Displacements as a function of length scale}
        \label{fig:LengthScaleDisplacements}
    \end{subfigure}
    \caption{Effects of the intrinsic micromorphic length scale on displacement field nonlocality}
\end{figure}

The length scale of the micromorphic Fung model has a direct impact on the displacement decay observed.
To compare our results to Grimmer and Notbohm we best-fit the affine and micromorphic Fung displacement fields to the expression $Ar^{-n}$ from $r_{inc}$ to $10 r_{inc}$.
The choice to not include the second $Br^n$ term from the equation used by Grimmer and Notbohm is due to the significantly larger domain used in this work.
Figure \ref{fig:ExponentComparison} shows how the best-fit exponents vary as a function of both contraction and length scale.
As the length scale approaches zero (relative to the domain), the micromorphic Fung model converges to the affine Fung best-fit exponent for that inclusion contraction percentage.
However, for all contraction percentages, increasing the length scale of the model causes the displacements to propagate further into the domain and result in a smaller magnitude of exponent $n$.
Figure \ref{fig:LengthScaleDisplacements} provides a visualization of this impact at 4 \% contraction.
Increasing the length scale of the micromorphic Fung model clearly causes displacements to propagate further into the domain for a given contraction.
The red displacement field, which has a small length scale, resembles the affine solution shown in figure \ref{fig:AMcomp4pcnt}. 

Figure \ref{fig:InclusionHelmholtzEnergy} shows how the total free energy of the system varies as a function of inclusion contraction.
Unlike the biaxial extension example in figure \ref{fig:BiaxialHelmholtzEnergy}, there is a significant difference between the affine and micromorphic Fung Helmholtz energies.
This difference is due to the higher order gradients (i.e. $\phi_{ij,k}$) that exist in the contracting inclusion problem, but are not present in the biaxial extension example.
Note that figure \ref{fig:InclusionHelmholtzEnergy} considers $l = 2$ mm, and using a smaller length scale would cause the micromorphic Helmholtz free energy to be closer to that of the affine Fung model for a given contraction percentage.

\subsection{Cylinder in Bending/Torsion}
The two aforementioned problems provide convenient simplifications which allow physically-meaningful results to be captured in 2-D.
However, the geometries of many fibrous biological materials are complex and require 3-D simulations to be accurate.
Tyznik and Notbohm used a cylindrical fiber network in both torsion and bending to study the characteristic length scales of the fibrous materials \cite{tyznik_length_2019}.

\begin{figure}[htbp]
    \centering
    \includegraphics[width=0.7\linewidth]{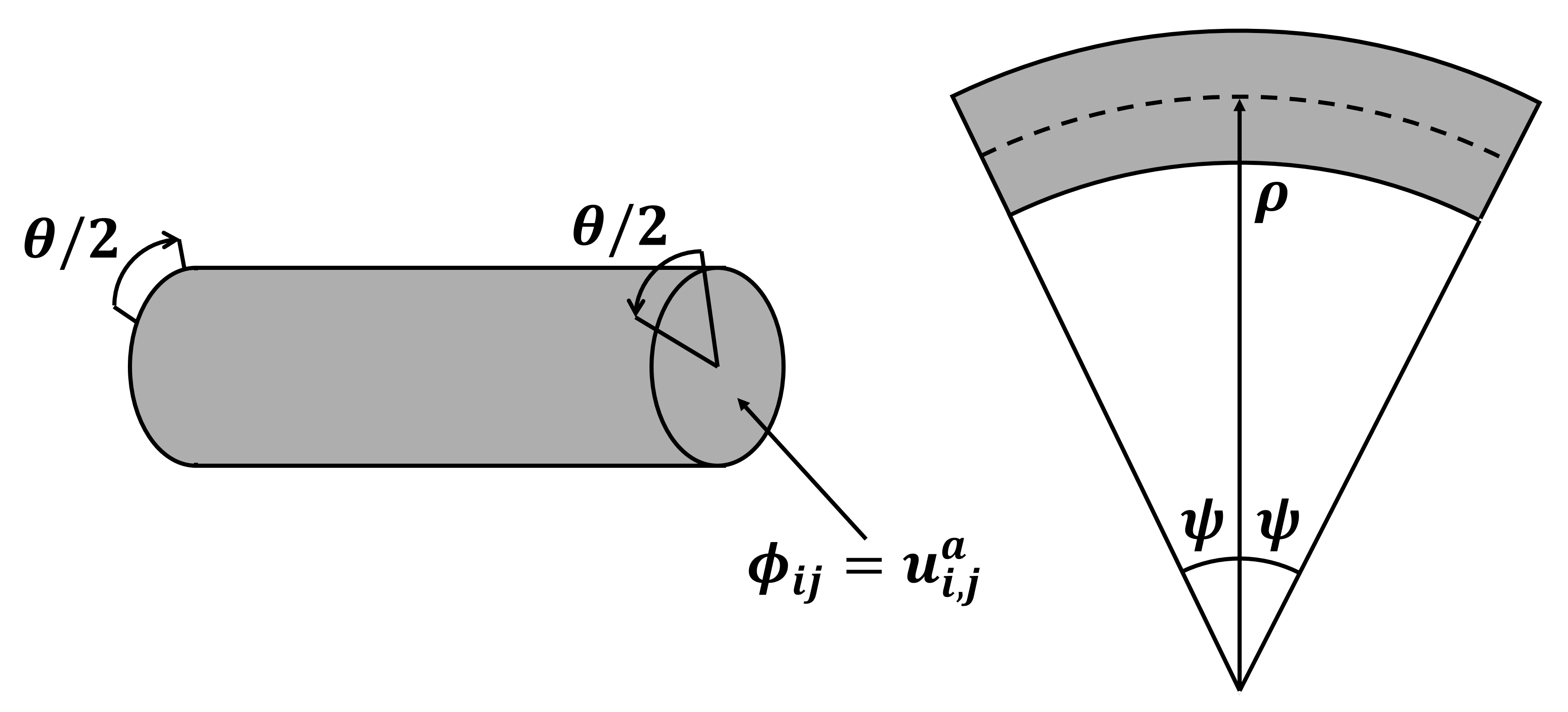}
    \caption{Cylinder loaded in both torsion and pure bending}
    \label{fig:CylinderSchematic}
\end{figure}

\begin{figure}[htbp]
    \centering
    \begin{subfigure}[b]{0.45\textwidth}
        \centering
        \includegraphics[width=0.7\textwidth]{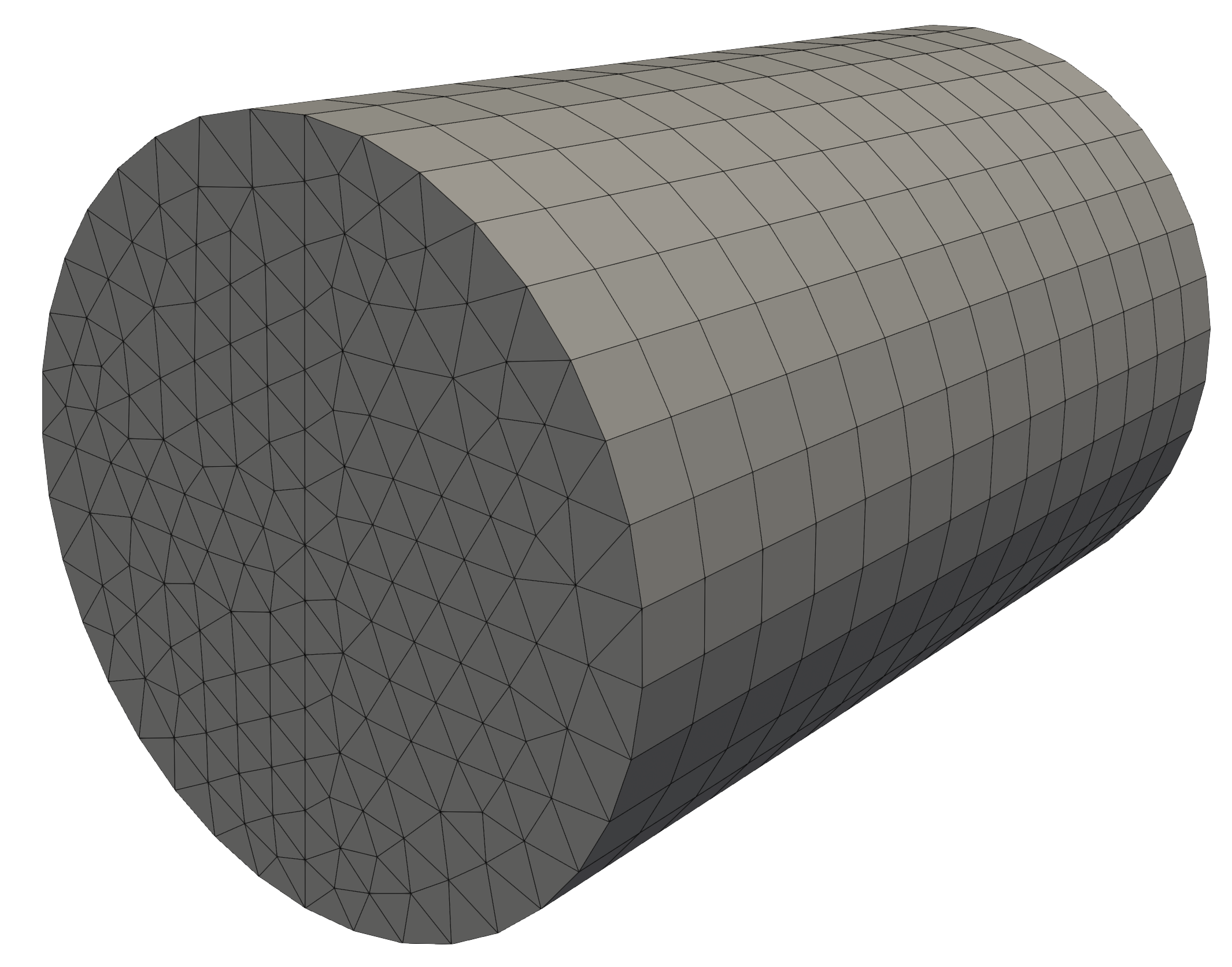}
        \caption{Cylinder mesh}
        \label{fig:CylinderMesh}
    \end{subfigure}
    \hfill
    \begin{subfigure}[b]{0.45\textwidth}
        \centering
        \includegraphics[width=\textwidth]{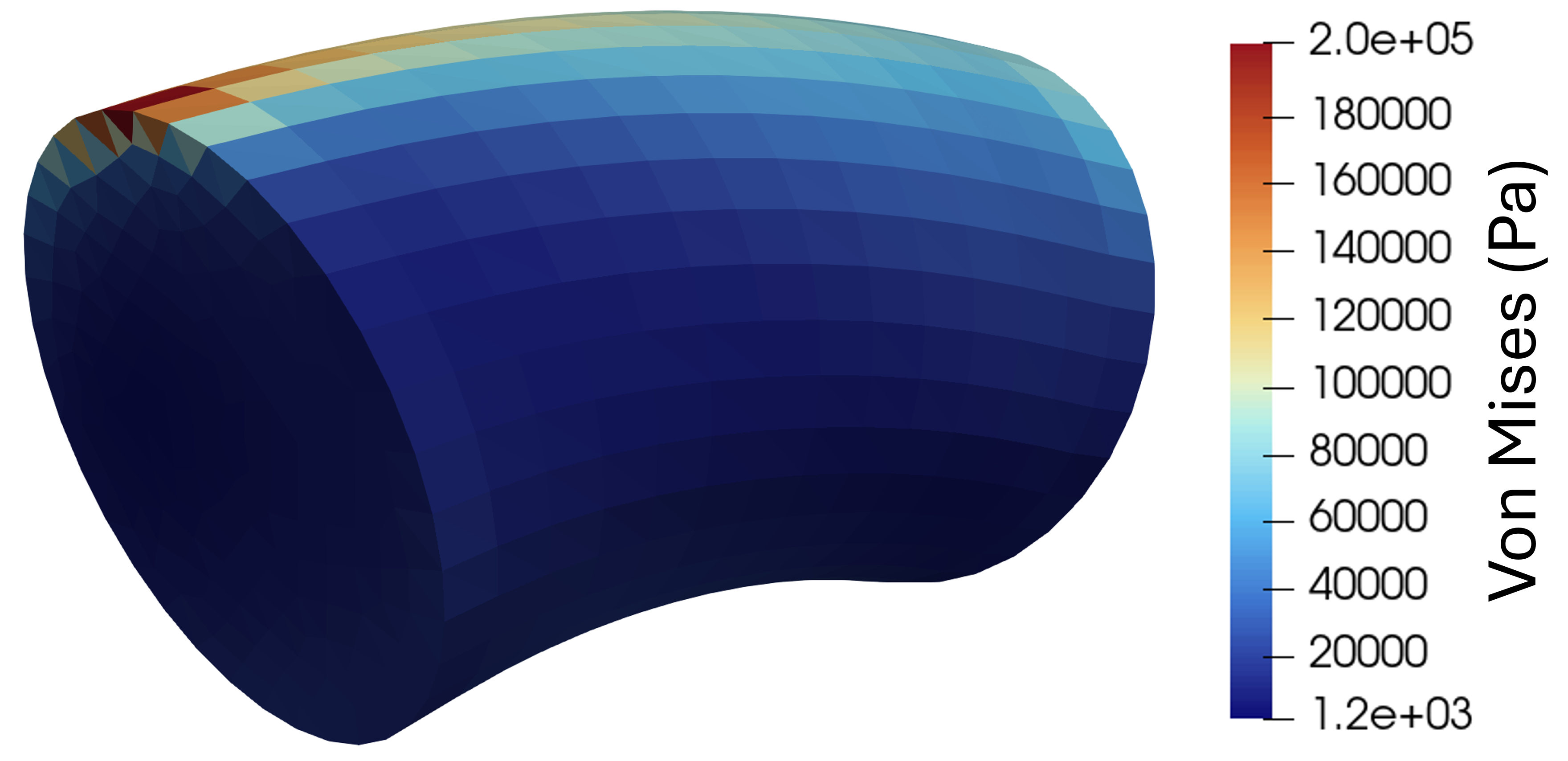}
        \caption{von Mises stress}
        \label{fig:CylinderVonMises}
    \end{subfigure}

    \vspace{1em}

    \begin{subfigure}[b]{0.45\textwidth}
        \centering
        \includegraphics[width=\textwidth]{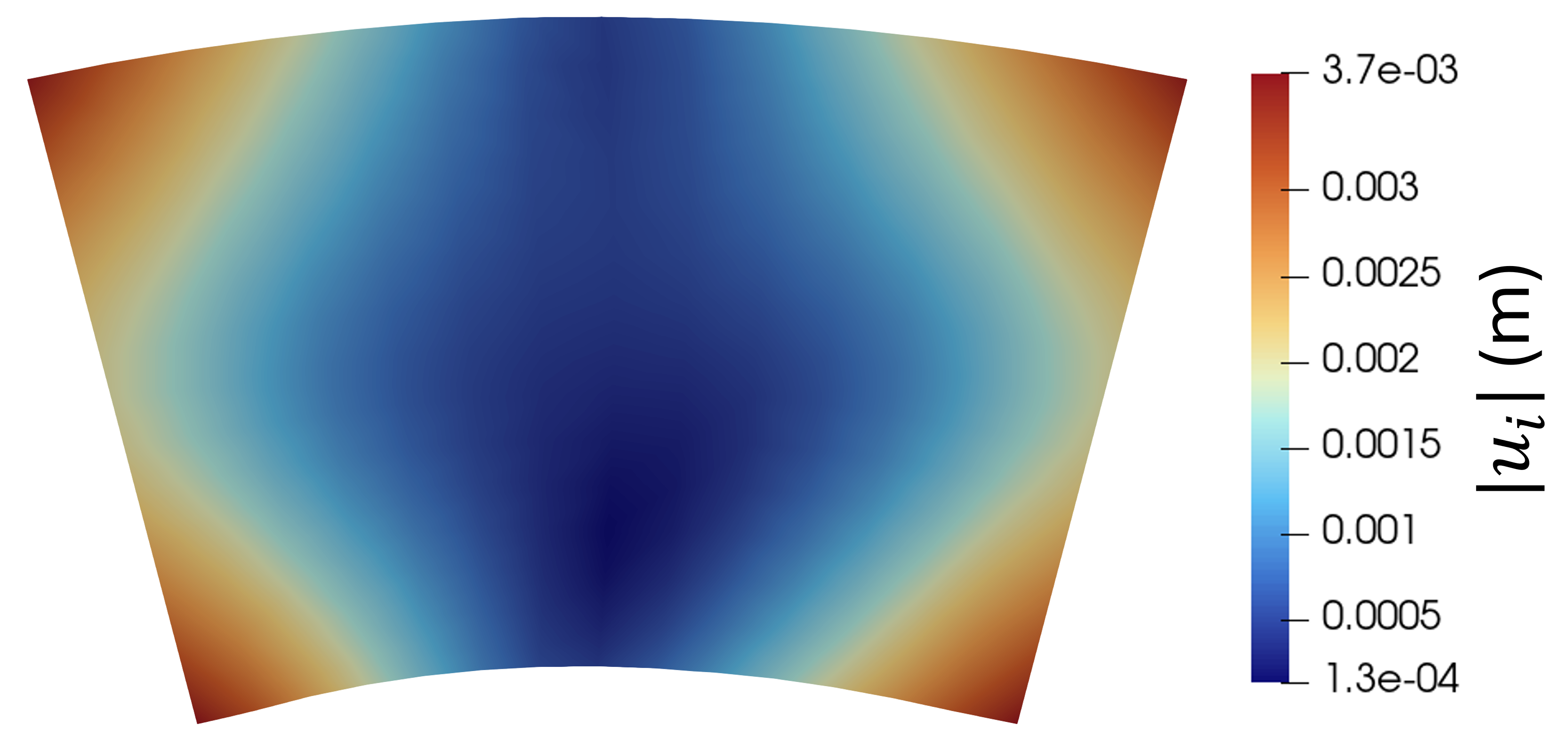}
        \caption{Displacement magnitude}
        \label{fig:CylinderDisplacementMagnitude}
    \end{subfigure}
    \hfill
    \begin{subfigure}[b]{0.45\textwidth}
        \centering
        \includegraphics[width=\textwidth]{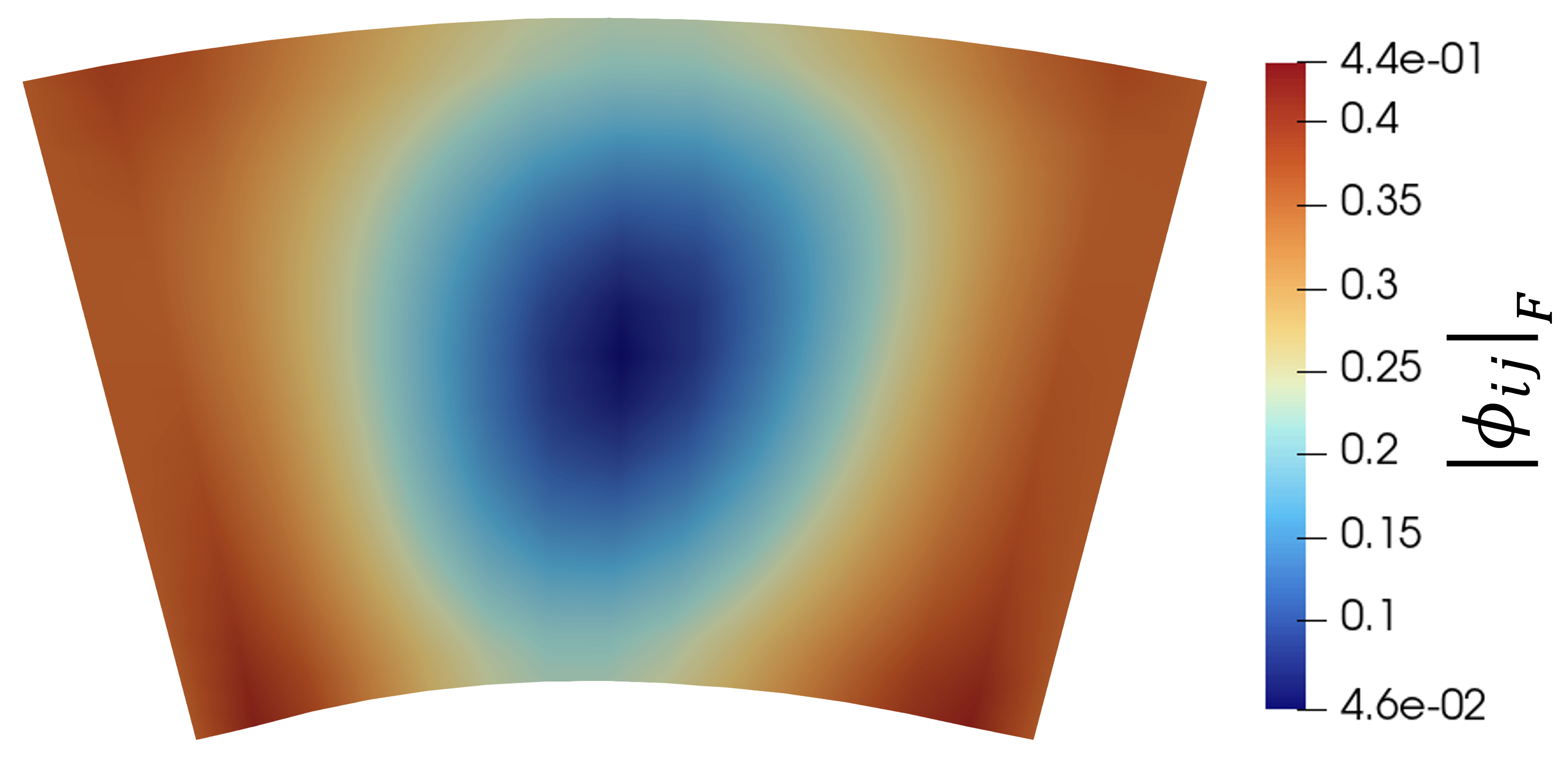}
        \caption{Micro displacement gradient magnitude}
        \label{fig:CylinderMDGMagnitude}
    \end{subfigure}

    \caption{Cylinder mesh and solution fields for bending and torsion}
    \label{fig:CylinderFields}
\end{figure}

To demonstrate the efficacy of our formulation and implementation in 3-D, we create and mesh a cylinder geometry which has a radius of 10 mm and a length of 30 mm which is shown in figure \ref{fig:CylinderMesh}.
Essential displacement boundary conditions are applied such that the cylinder is bent to a centerline radius of $\rho$ with angle $2 \psi$ between the faces and each face is rotated by an angle $\theta/2$ as shown in figure \ref{fig:CylinderSchematic}.
Note that for a given cylinder length the bending radius $\rho$ and half-angle $\psi$ are not independent, and therefore solely $\psi$ is prescribed to determine 
the essential boundary conditions. 
The displacement boundary conditions are then differentiated to obtain the approximate displacement gradient, the values of which are used as micro displacement gradient essential boundary conditions.

Figure \ref{fig:CylinderFields} shows von Mises stress \ref{fig:CylinderVonMises}, midplane displacement magnitude \ref{fig:CylinderDisplacementMagnitude}, and midplane micro displacement gradient magnitude \ref{fig:CylinderMDGMagnitude} for the bending and torsion angles of $\theta = 20$ degrees and $\psi = 15$ degrees respectively.
The maximum von Mises stress occurs on the top surface adjacent to the face, which is consistent with a superposition of bending and torsion loading.
We note that the midplane fields shown in figures \ref{fig:CylinderDisplacementMagnitude} and \ref{fig:CylinderMDGMagnitude} are not exactly symmetric, which is expected due to the significant anisotropy of the Fung material parameters in table \ref{tab:MaterialProperties}.
Here the magnitude of the micro displacement gradient is computed in the Frorbenius norm $|\phi_{ij}|_F = \sqrt{\phi_{ij} \phi_{ij}}$.
The micro displacement gradient increases in magnitude towards the top and bottom of the plane, while it remains an order of magnitude smaller near the neutral axis.
It is maximum in magnitude adjacent to either boundary due to the torsion loading applied, which creates relatively large off-diagonal components of $\phi_{ij}$ due to both rotations and shears.

\section{Conclusions} \label{sec:Conclusion}
    We implemented a finite-deformation strain-stiffening micromorphic material model to better-capture the nonlocal, nonaffine and nonlinear behavior of fibrous materials at the continuum scale into the MFEM finite-element framework.
While affine representations such as Sun and Sacks \cite{sun2005finite} can describe the exponential strain-stiffening exhibited by these materials, the effects of nonlocal interactions spanning fibers require additional mechanics.
The model presented in this work captures these interactions at the continuum scale by accounting for higher-order gradients, and can reproduce the exponential strain-stiffening in Sun and Sacks \cite{sun2005finite} as well as the nonlocal displacement fields in Grimmer and Notbohm \cite{GrimmerDisplacementPropagationFibrous2018}.
We also demonstrate the model's non-trivial extension into 3-D using the cylinder loaded in both torsion and bending.

The novel formulation presented in this work enables physical interpretability of many of the micromorphic material parameters, which represents progress towards one of the major challenges associated with using the micromorphic material model.
This motivates further research into obtaining material-specific constants for these material parameters using something like multiscale computational homogenization \cite{mersonNewOpensourceFramework2024, mazouni_micormorphic_homogenization_2026}.
Additionally, the micro displacement gradient $\phi_{ij}$ solution field in this formulation has a clear interpretation as the microstructural stretches, shears, and rotations which improves the understanding of the boundary conditions applied.
This enables us to use gradients of the displacement field on the boundary to obtain boundary conditions for the micro displacement gradient $\phi_{ij}$, which in other formulations causes undesirable boundary layers.

\bibliographystyle{elsarticle-num}
\bibliography{references.bib}
\appendix

\section{Method of Manufactured Solutions Error Plots} \label{app:MoMS_plots}
    Verifying the model using method of manufactured solutions results in the following error fields.
\begin{figure}[htbp]
    \centering
    \includegraphics[width=0.6\textwidth]{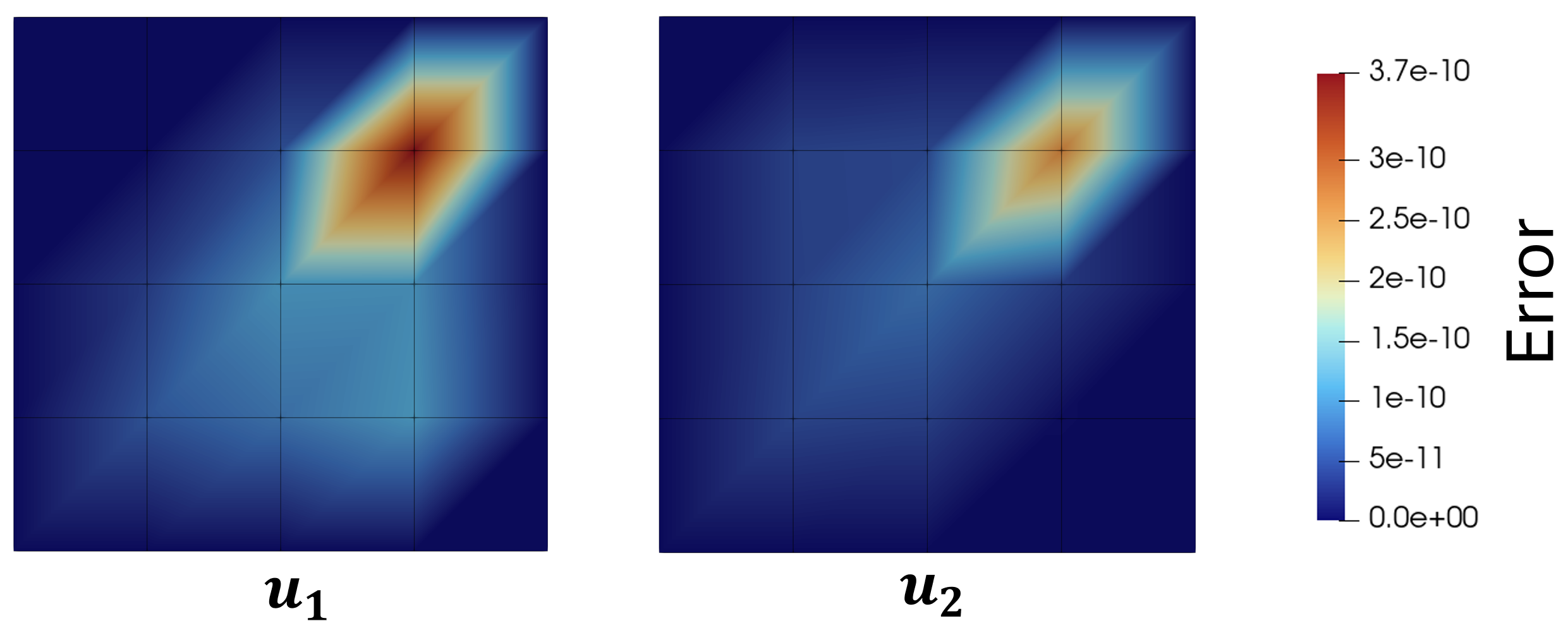}
    \caption{Method of manufactured solutions field error for $u_i$}
    \label{fig:u_mms_error}
\end{figure}
\begin{figure}[htbp]
    \centering
    \includegraphics[width=0.6\textwidth]{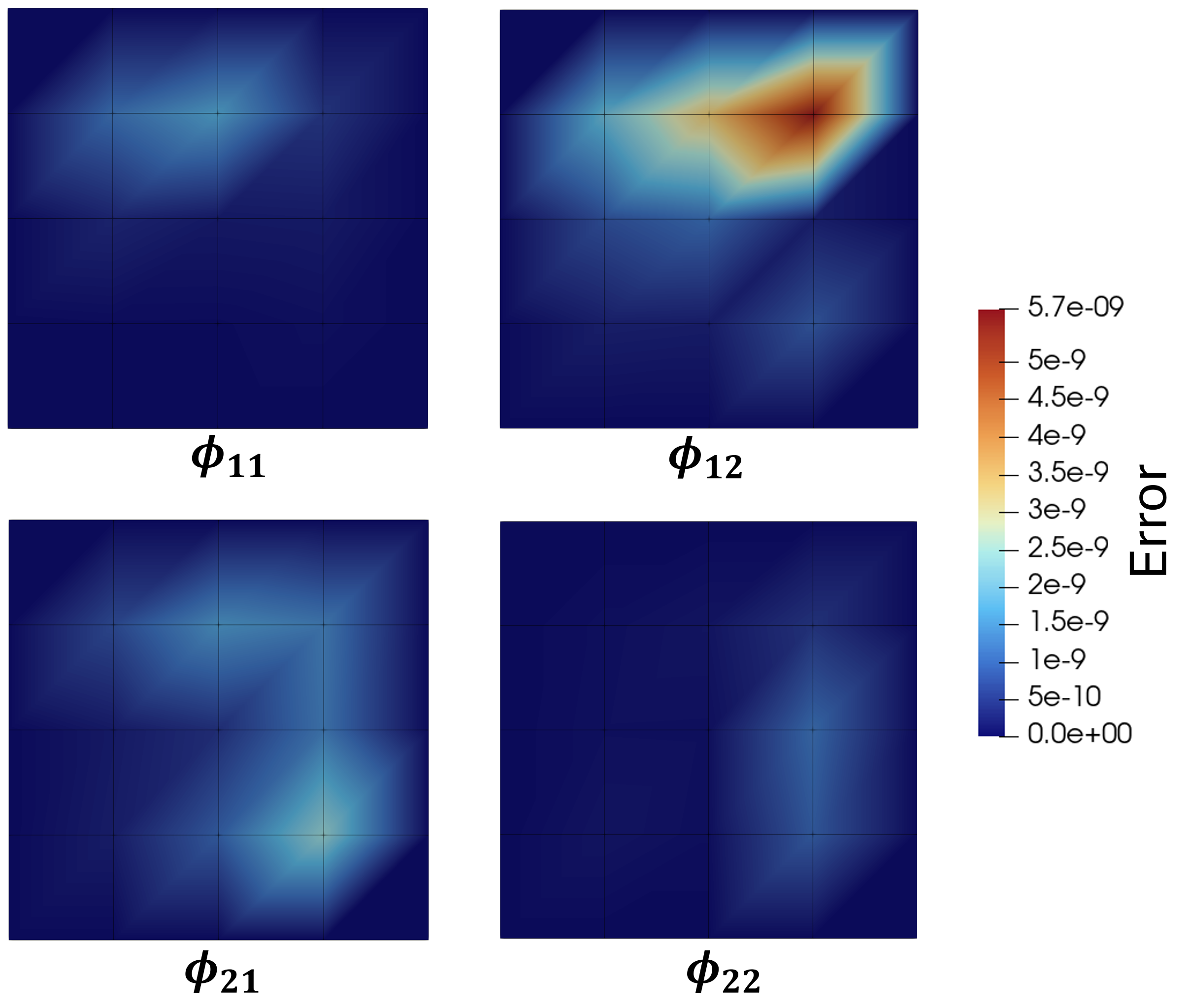}
    \caption{Method of manufactured solutions error field for $\phi_{ij}$}
    \label{fig:phi_mms_error}
\end{figure}

\end{document}